\documentclass[11pt,a4paper]{article}
\usepackage[utf8]{inputenc}
\usepackage[T1]{fontenc}
\usepackage{lmodern}
\usepackage[margin=0.95in]{geometry}
\usepackage{amsmath,amssymb,amsthm}
\usepackage{booktabs}
\usepackage{array}
\usepackage{xcolor}
\usepackage{listings}
\usepackage[hyphens]{url}
\usepackage[colorlinks=true,linkcolor=blue!60!black,citecolor=blue!60!black,urlcolor=blue!60!black]{hyperref}

\newtheorem{theorem}{Theorem}
\newtheorem{lemma}{Lemma}
\newtheorem{corollary}{Corollary}
\newtheorem{proposition}{Proposition}
\newtheorem{remark}{Remark}

\title{\textbf{Exact Prefix Counts and Conditional Collision Costs for 39-Step SHA-256}}
\author{Sebastian R.\ Wain\\\texttt{srw@egont.xyz}}
\date{December 2026}

\begin{document}
\maketitle
\vspace{-1.2em}

\begin{abstract}
We study two-block collisions for SHA-256 reduced to 39 steps from the standard initial value. Extending the joint message-word pinning method of Gong et al., we fix $W_{16}$ and $W_{17}$ via Dual-$Q_0$ inversion while allowing an inner state word ($a_2$) to vary alongside outer $a_0$ trials. Under the uniform chaining-value model, we derive the exact expected number of eligible prefixes for a fixed differential path with full root enumeration and characterize the distribution of their continuations. We also derive first-collision bounds for single-path variants.

We pack candidates from several related paths into shared cache lines. On a 10-core Apple M1 Max CPU using $48.01\,\text{GiB}$ of precomputed table payload, our implementation processes 121.8 million prefix trials per second. We verified all 3,182 reported prefix hits through step~17. Combining this throughput with modeled root retention and tail probability gives a conditional estimate of $2^{87.68}$ scalar 39-step compression equivalents per expected collision on that platform. The estimate amortizes table construction and excludes the cost of checking rare continuations.
\end{abstract}

\section{Introduction}

Differential collision cryptanalysis of step-reduced SHA-256 builds on the generalized characteristic framework of Mendel, Nad, and Schl\"{a}ffer~\cite{MNS11,MNS13} and Prokop~\cite{Prokop16}. Recent 2026 advances demonstrated a concrete standard-IV collision for 38-step SHA-256~\cite{Goldzweig26} (at $2^{54.8}$ compressions, excluding table-access charges) and theoretical 39-step standard-IV collision attacks below the $2^{128}$ birthday bound~\cite{Gong26} ($2^{108.80}$ scalar compressions per expected collision, and $2^{124.6}$ worst-case first-collision upper bound under the uniform-CV model). Independently, Porechna et al.~\cite{Porechna26} estimate $2^{98.7}$ compression equivalents per expected 39-step collision using $1\,\text{MiB}$ of memory under a bit-sliced cost model and stated heuristic assumptions; they trace their two-free-word variant to Wain's October~17 HashSmash filing~\cite{WainHashSmash26}.

Throughout this paper, we strictly separate \emph{proved algebraic and uniform-CV theorems}, \emph{measured hardware performance on real built full-$2^{32}$-coverage tables}, and \emph{cryptanalytic modeling assumptions}:
\begin{enumerate}
\item \textbf{Exact algebra, uniform-CV transfer, and single-spine bounds:} Exact Dual-$Q_0$ decomposition (Theorem~\ref{thm:dualq0}), exact $\mathrm{MAJ}$--$\mathrm{CH}$ cancellation (Lemma~\ref{lem:cancel}), an exact $2^{32}$ $Q_0$ multiplicity audit ($\max_g |Q_0^{-1}(g)| = 14$, Section~\ref{sec:csr}), exhaustive classification of the dense single-$E_{11}$ spine ($|T|=1{,}504{,}512$, Section~\ref{sec:e11}), our Uniform-CV Expected Count and Exact Tail Transfer Theorem (Theorem~\ref{thm:transfer}), Markov worst-case bounds (Corollary~\ref{cor:first}), and first-collision sampling bounds via a $B{=}64$ singleton inequality ($p_{\mathrm{first}} \ge \mathbb{E}[Z\,\mathbf{1}_{\{M=1\}}]$) and strict $B{=}1$ Bernoulli sampling ($A_{\mathrm{ber}}$, Proposition~\ref{prop:smax1}).
\item \textbf{Bit-permuted cache-line packing and multi-$E_{11}$ hardware engines (conditional projections):} Permuting carry-coupled intermediate bits into DRAM cache lines lifts effective Stage-1 coverage by $4.00\times$--$4.72\times$ for a fixed $E_{11}$ (Section~\ref{sec:perm1}). Extending this across compatible $E_{11}$ siblings sharing Stage-1 lookups and $\gamma_9$ raises effective one-root mass into the $159\,\text{M}$--$358\,\text{M}$ range (Section~\ref{sec:perm2}). On a 10-core Apple M1 Max CPU with $48.01\,\text{GiB}$ of precomputed table payload, our flagship centroid-nested implementation achieves $8.21\,\text{ns}$ per outer trial ($121.8\,\text{M}\,a_0/\text{s}$, $3{,}182/3{,}182$ prefix hits verified through step~17), yielding a conditional projected cost of $\mathbf{2^{87.68}}$ scalar equivalents ($\mathbf{2^{87.86}}$ LCB; $\mathbf{2^{90.79}}$ ARMv8 HW), alongside a $32.00\,\text{GiB}$ zero-overflow variant projecting $\mathbf{2^{88.05}}$ scalar ($\mathbf{2^{91.17}}$ HW). Across all built prefix engines we verify $\mathbf{466{,}384/466{,}384}$ live $r=0\dots 17$ hits ($\text{fail}=0$) plus paired standard-IV prefix witnesses.
\item \textbf{Tail ablation, structural rigidity, and higher-step obstructions:} An 11-row sensitivity ablation of the filtered tail event $E_{\mathrm{filt}}$ ($-0.198$ to $+0.054$ bits, Section~\ref{sec:tail}); for the fixed prefix and message-difference schedule, exactly one of the $9.47$ billion pairs examined under the low-NAF filter meets the stated output-weight criterion; middle-word 39-step $\mathbb{F}_2$ nullspace classification (dimension~2); exact 32-bit modular commutator classification ($b\in\{29,30,31\}$); local step-17 minimality and restricted $V_3$/$b{=}31$ solver-reported \textup{\textsf{UNSAT}} instances; the $8\le R_1\le 16$ vs.\ $R_1=17$ proof boundary (Remark~\ref{rem:stdiv}); and a separate 40-step nonlinear closure obstruction (Section~\ref{sec:bounds}). The collision estimates concern 39 of SHA-256's 64 steps.
\end{enumerate}

\begin{table}[t]
\centering
\caption{39-step SHA-256 collision complexities under the uniform-CV model. We distinguish proved/verified single-spine first-collision bounds from conditional expected-collision projections combining measured prefix throughput on built full-$2^{32}$-coverage 10-core Apple M1 Max engines (calibrated against scalar SHA-39 $12.63$--$12.94\,\text{ns/comp}$ and ARMv8 \texttt{SHA256H} $1.49$--$1.81\,\text{ns/comp}$) with modeled SMC tail probabilities. The Payload column reports allocated table payload (excluding stacks/plans/OS overhead). Headline projections amortize one-time table construction, omit rare $r{\ge}18$ / full-tail checks, and in \texttt{10b/23e/23f} normalize dynamic entry-stealing prefix runs against fixed per-thread calibration quotas on the 8P+2E host; all 99\% LCBs reflect 8-seed matched SMC uncertainty only.}
\label{tab:summary}
\scriptsize
\setlength{\tabcolsep}{0.8pt}
\begin{tabular}{@{}lcccc@{}}
\toprule
\textbf{Work / Engine Configuration} & \textbf{Payload} & \textbf{Metric / Status} & \textbf{Mean (99\% LCB)} & \textbf{ARMv8 HW (LCB)} \\
\midrule
Generic birthday & --- & Exp.\ / 1st coll. & $2^{128.00}$ & $2^{128.00}$ \\
Gong et al.~\cite{Gong26} (T23, joint, scalar) & $17.0\,$GiB & Exp.\ / Worst 1st & $2^{108.80}$ / $2^{124.6}$ & --- \\
\midrule
\multicolumn{5}{@{}l}{\emph{Single-spine abstract outer-$a_0$ bounds \& conditional projections ($1$/$a_0$):}} \\
Single-$E_{11}$ $v^\star$ ($|T|{=}1.50\,$M, \texttt{c101}) & --- & Exp.\ ($a_0$) & $2^{95.60}$ ($2^{95.80}$) & --- \\
Single-$E_{11}$ $v^\star$ singleton ($B{=}64$, \texttt{9a}) & --- & 1st-coll.\ ceiling & $2^{95.56}$ ($2^{95.81}$) & --- \\
Single-$E_{11}$ $v^\star$ $A_{\mathrm{ber}}$ ($B{=}1$, \texttt{9a})$^{\parallel}$ & --- & Direct 1st-coll. & $2^{96.86}$ ($2^{97.12}$) & --- \\
Single-$E_{11}$ $v^\star$ Markov ($B{=}1$, $s_{\max}{=}196$) & --- & Worst 1st-coll. & $2^{103.22}$ ($2^{103.41}$) & --- \\
Monster~\#1 single-$v^\star$ ($\mathtt{287db117}$: $33.23\,$M) & --- & Cond.\ exp.\ ($a_0$) & $2^{91.17}$ ($2^{91.36}$) & --- \\
Monster~\#2 single-$v^\star$ ($\mathtt{28b7f117}$: $62.96\,$M) & --- & Cond.\ exp.\ ($a_0$) & $2^{90.25}$ ($2^{90.45}$) & --- \\
Monster~\#1 Centroid $k{=}5$ 1R ($159.18\,$M, $Q_0$) & --- & Cond.\ exp.\ ($a_0$) & $2^{88.91}$ ($2^{89.09}$) & --- \\
Monster~\#2 $k{=}7$ all-$\gamma_{10}$ ($1{,}058.86\,$M) & --- & Cond.\ exp.\ ($a_0$) & $\mathbf{2^{86.17}}$ ($\mathbf{2^{86.38}}$) & --- \\
\midrule
\multicolumn{5}{@{}l}{\emph{Built single-$E_{11}$ M1 Max engines (10 cores, vs.\ scalar SHA-39 \& ARMv8 \texttt{SHA256H}):}} \\
\texttt{CSR-128B} ($v^\star$, $B{=}64$ exp.\ / $A_{\mathrm{ber}}$ $B{=}1$)$^{\parallel}$ & $18.13\,$GiB & Exp.\ / 1st-coll. & $2^{94.24}$ / $\mathbf{2^{97.34}}$ & $2^{97.01}$ / $\mathbf{2^{98.76}}$ \\
\texttt{Perm16-Full}$^\dagger$ ($k{=}4$, full, $B{=}256$) & $32.02\,$GiB & Cond.\ exp. & $2^{93.19}$ ($2^{93.39}$) & $2^{96.18}$ ($2^{96.38}$) \\
\texttt{Perm64-Flat} ($k{=}6$, 0 ovf., $150$K) & $16.00\,$GiB & Cond.\ exp. & $2^{93.22}$ ($2^{93.42}$) & $2^{96.20}$ ($2^{96.40}$) \\
\texttt{Perm32-Hybrid}$^\ddagger$ ($k{=}5$, $7.06\,$ns, $B{=}256$) & $24.36\,$GiB & Cond.\ exp. & $2^{92.85}$ ($2^{93.11}$) & $2^{95.85}$ ($2^{96.10}$) \\
\midrule
\multicolumn{5}{@{}l}{\emph{Built Multi-$E_{11}$ M1 Max engines ($12.63$--$12.94$ / $1.49$--$1.54\,$ns; conditional expected projections):}} \\
\texttt{32G-PureFlat} 1L (\texttt{17f}, 0 ovf., $6.73\,$ns) & $32.00\,$GiB & Cond.\ exp.\ (0 ovf.) & $2^{89.04}$ ($2^{89.22}$) & $2^{92.07}$ ($2^{92.26}$) \\
\texttt{DoublePerm-48G} 1.5L (\texttt{17f}, M1, $8.04\,$ns) & $48.01\,$GiB & Cond.\ exp. & $2^{88.46}$ ($2^{88.64}$) & $2^{91.50}$ ($2^{91.68}$) \\
\texttt{M2-Perm16Full} $k{=}5$ 4Q (\texttt{18h}, M2, $13.25\,$ns) & $48.01\,$GiB & Cond.\ exp. & $2^{88.38}$ ($2^{88.59}$) & $2^{91.47}$ ($2^{91.68}$) \\
\texttt{Centroid-48G} $k{=}6,7$ 200K (\texttt{18i}, $11.2$--$16.8\,$ns) & $48.01\,$GiB & Cond.\ exp. & $2^{88.14}$ ($2^{88.32}$) & $2^{91.22}$ ($2^{91.40}$) \\
\textbf{\texttt{SelfTag-32G} S2-4W $k{=}6$} (\texttt{23f}, 0 ovf., $8.60\,$ns) & $32.00\,$GiB & \textbf{Cond.\ exp.\ (0 ovf.)} & $\mathbf{2^{88.05}}$ ($\mathbf{2^{88.24}}$) & $\mathbf{2^{91.17}}$ ($\mathbf{2^{91.35}}$) \\
\textbf{\texttt{Centroid-48G-Opt} $k{=}5$} (\texttt{23e}, $5.58\,$ns) & $48.01\,$GiB & \textbf{Cond.\ exp.} & $\mathbf{2^{87.71}}$ ($\mathbf{2^{87.89}}$) & $\mathbf{2^{90.81}}$ ($\mathbf{2^{91.00}}$) \\
\textbf{\texttt{Centroid-48G-Opt} $k{=}6$}$^\S$ (\texttt{23e}, $8.21\,$ns) & $48.01\,$GiB & \textbf{Cond.\ exp.} & $\mathbf{2^{87.68}}$ ($\mathbf{2^{87.86}}$) & $\mathbf{2^{90.79}}$ ($\mathbf{2^{90.97}}$) \\
\bottomrule
\end{tabular}

\vspace{0.25em}
\raggedright\scriptsize $^\dagger$\texttt{Perm16-Full} conservatively uses canonical $2^{93.3627}$ (direct SMC $2^{93.2846}$). $^\ddagger$\texttt{Perm32-Hybrid} conservatively uses direct SMC $2^{93.7222}$ (early-exit $B{=}256$ timing $7.16\,\text{ns} \Rightarrow 2^{92.87}$/$2^{95.87}$ projected).\\
$^\S$\texttt{Centroid-48G-Opt} (\texttt{exp\_r39\_23e}) and \texttt{Centroid-48G} (\texttt{18i}) share the identical 1-root $Q_0^{-1}$ image set, canonical \texttt{17e} $p_{\mathrm{tail}}{=}2^{-74.3531}$ (LCB $2^{-74.5350}$), and conservative $158.80\,$M/$238.33\,$M/$357.11\,$M masses (exact $2^{32}$ $Q_0$-weighted \texttt{20n} gives $+0.24\%$ higher mass and direct $k{=}5$ uniform-root SMC $p_{\mathrm{tail}}{=}2^{-74.3779}$ / LCB $2^{-74.5365}$). Headline $k{=}6, B{=}512$ rows in \texttt{23e} and \texttt{23f} execute $100{,}000$ entries ($51.2\,$M $a_0$ trials; final $k{=}6, B{=}256$ in \texttt{23e} uses $200{,}000$, and $k{=}7, B{=}256$ in \texttt{23e}/\texttt{23f} uses $150{,}000$). These multi-$E_{11}$ figures combine measured prefix throughput with modeled tail probability under CAS-winner/product retention and $k{=}6$ canonical tail assumptions as conditional projections, not established first-collision bounds (Section~\ref{sec:perm2}).\\
$^\parallel$\texttt{9a} direct joint weighted $A_{\mathrm{ber}}$ gives $2^{96.8638}$ ($2^{97.1249}$ tail-LCB); the uniform-root $(1-h_0/2^{32})^2$ comparison with \texttt{c101} tail gives $2^{96.92}$ ($2^{97.11}$); built \texttt{CSR-128B} (\texttt{10b}, calibrated at $12.83\,\text{ns}$ scalar / $1.81\,\text{ns}$ ARM) uses the earlier joint SMC $2^{96.9098}$ ($2^{97.1144}$ LCB, \texttt{task-6625.log}) and reports scalar-CV timing ($17.31\,\text{ns}$) for the scalar column ($2^{97.34}$) and HW-CV timing ($6.54\,\text{ns}$) for the ARM column ($2^{98.76}$).
\end{table}

\section{Preliminaries and Notation}

SHA-256 operates on 32-bit words in $\mathbb{Z}_{2^{32}}$~\cite{FIPS180}. We index internal state arrays $A[0\dots 42]$ and $E[0\dots 42]$ with chaining value $\mathrm{cv} = (\mathrm{cv}_0, \dots, \mathrm{cv}_7)$ placed at $A[3-j] = \mathrm{cv}_j$ and $E[3-j] = \mathrm{cv}_{4+j}$ ($j \in \{0,1,2,3\}$). For step $r \in \{0, \dots, 38\}$ with $\mathrm{idx} = r + 4$:
\begin{align}
T_1 &= E[\mathrm{idx}-4] + \Sigma_1(E[\mathrm{idx}-1]) + \mathrm{CH}(E[\mathrm{idx}-1], E[\mathrm{idx}-2], E[\mathrm{idx}-3]) + K_r + W_r, \\
T_2 &= \Sigma_0(A[\mathrm{idx}-1]) + \mathrm{MAJ}(A[\mathrm{idx}-1], A[\mathrm{idx}-2], A[\mathrm{idx}-3]), \\
E[\mathrm{idx}] &= A[\mathrm{idx}-4] + T_1, \qquad A[\mathrm{idx}] = T_1 + T_2,
\end{align}
and $W_r = \sigma_1(W_{r-2}) + W_{r-7} + \sigma_0(W_{r-15}) + W_{r-16} \pmod{2^{32}}$ for $r \ge 16$. We write $h = (a_0, a_1, a_2) = (A[4], A[5], A[6])$ and $Q_0(u) := \sigma_0(u) - u \pmod{2^{32}}$.

We build on the 39-step differential characteristic of Li et al.~\cite[Tables~21 and~23]{Li26} (archived alongside its Table~23 SFS pair in \texttt{audit\_scripts/T23.dat}) and instantiate our fixed-tail reference $V_2$ using the distinct 39-step semi-free-start colliding pair $(\mathrm{CV}_{V_2}, M_X, M_Y)$ with digest $\mathtt{8b102414\dots 0d39f69}$ satisfying those identical signed rows (generated in commit \texttt{5f8e6192} of the HashSmash / Porechna et al.~\cite{Porechna26} lineage and listed explicitly in \texttt{verify\_r39\_breakthrough.py}), active on $\{8,9,10,11,12,16,17,24,26\}$, with targets $W_{16}^\star = \mathtt{0xBCA1C321}$, $W_{17}^\star = \mathtt{0x71E9BA98}$, differences $\Delta W_8 = \mathtt{0x40000000}$, $\Delta W_9 = \mathtt{0xF7801000}$, $\Delta W_{10} = \mathtt{0xC0000000}$, $\Delta W_{11} = \mathtt{0x0601DCD4}$, $\Delta W_{12} = \mathtt{0xFFEFE800}$, and $\sigma_0$-filter events $F_r(W_r) \iff \sigma_0(W_r + \Delta W_r) - \sigma_0(W_r) = T_r$ ($T_8 = T_{10} = \mathtt{0x087FF000}$, $T_9 = \mathtt{0x03010000}$), with solution sets $U_8, U_9 \subseteq \mathbb{Z}_{2^{32}}$.

\section{Dual-\texorpdfstring{$Q_0$}{Q0} Joint Pinning and Feedback Coupling}

\begin{theorem}[Dual-$Q_0$ Algebraic Decomposition]
\label{thm:dualq0}
Fix $\mathrm{cv}$ and a forward-consistent dense spine $(A[7\dots 21], E[11\dots 21])$. Define $T_{2,0} = \Sigma_0(\mathrm{cv}_0) + \mathrm{MAJ}(\mathrm{cv}_0, \mathrm{cv}_1, \mathrm{cv}_2)$, $e_0(a_0) = a_0 + \mathrm{cv}_3 - T_{2,0}$, $k_0 = -T_{2,0} - \mathrm{cv}_7 - \Sigma_1(\mathrm{cv}_4) - \mathrm{CH}(\mathrm{cv}_4, \mathrm{cv}_5, \mathrm{cv}_6) - K_0$, $f_1(a_0) = \Sigma_0(a_0) + \mathrm{MAJ}(a_0, \mathrm{cv}_0, \mathrm{cv}_1) + \Sigma_1(e_0) + \mathrm{CH}(e_0, \mathrm{cv}_4, \mathrm{cv}_5)$, $c_6 = A[10] - \Sigma_0(A[9]) - \mathrm{MAJ}(A[9], A[8], A[7])$, and
\begin{equation}
v(a_2) := \mathrm{MAJ}(A[8], A[7], a_2) - \mathrm{CH}(E[12], E[11], a_2 + c_6) \pmod{2^{32}}.
\end{equation}
Then:
\begin{enumerate}
\item With $W_0 = a_0 + k_0$, $W_1 = a_1 - f_1(a_0) - \mathrm{cv}_6 - K_1$, and $W_9 = \gamma_9 + v(a_2) - a_1$, we have $W_{16} = W_{16}^\star$ if and only if
\begin{equation}
Q_0(W_1) = g_{16}(\mathrm{cv}, a_0, v(a_2)) := W_{16}^\star - \sigma_1(W_{14}) - \gamma_9 - v(a_2) - k_0 + \mathrm{cv}_6 + K_1 + f_1(a_0) - a_0.
\end{equation}
\item With $e_1 = \mathrm{cv}_2 + a_1 - \Sigma_0(a_0) - \mathrm{MAJ}(a_0, \mathrm{cv}_0, \mathrm{cv}_1)$, $c_2(a_0, a_1) = -\Sigma_0(a_1) - \mathrm{MAJ}(a_1, a_0, \mathrm{cv}_0) - \mathrm{cv}_5 - \Sigma_1(e_1) - \mathrm{CH}(e_1, e_0, \mathrm{cv}_4) - K_2$, $W_2 = a_2 + c_2$, and $W_{10} = \gamma_{10} - a_2$, we have $W_{17} = W_{17}^\star$ if and only if
\begin{equation}
Q_0(W_2) = g_{17}(\mathrm{cv}, a_0, W_1) := W_{17}^\star - \sigma_1(W_{15}) - \gamma_{10} - c_2(a_0, a_1) - W_1.
\end{equation}
\item On the fixed $V_2$ branch relations ($\Delta A[7\dots 11] = 0$, $\Delta E[11] = 0$, $\Delta E[12] = \mathtt{0x40000000}$, and $\Delta(E[13] - A[9] - \Sigma_1(E[12])) = \mathtt{0xF7801000}$), when $E_0[12]_{30} = 0$ and $((a_2 + c_6) \gg 30) \bmod 2 = (E[11] \gg 30) \bmod 2$, we have $\Delta E[10] = 0$, the step-9 $\mathrm{CH}$ difference vanishes identically, and $\Delta W_9 = \mathtt{0xF7801000}$ is preserved.
\end{enumerate}
\end{theorem}

\begin{lemma}[Exact $\mathrm{MAJ}$--$\mathrm{CH}$ Cancellation]
\label{lem:cancel}
For all $a_8, a_7, e_{12}, e_{11}, a_2 \in \mathbb{Z}_{2^{32}}$, if $(a_8 \oplus a_7) = \overline{e_{12}}$ and $c_6 = 0$, then $v(a_2) = (a_8 \land a_7) - (e_{12} \land e_{11})$ is independent of $a_2$.
\end{lemma}

\section{Exact \texorpdfstring{$Q_0$}{Q0} Multiplicity Audit and Built M1 Max CSR Architectures}
\label{sec:csr}

An exhaustive $2^{32}$-input sweep (\texttt{audit\_scripts/c91\_q0\_audit.c}, $32.7\,\text{s}$ on 8-core Apple M3, checksum $\sum_k h_k = \sum_k k h_k = 2^{32}$) determines the exact preimage multiplicity distribution $K(g) = |Q_0^{-1}(g)|$ for uniform $g \in \mathbb{Z}_{2^{32}}$:
\begin{center}
\footnotesize
\begin{tabular}{@{}lcccccc@{}}
\toprule
Multiplicity $k$ & $0$ & $1$ & $2$ & $3$ & $4$ & $5\dots 14$ \\
\midrule
Buckets $h_k$ & $1{,}573{,}363{,}668$ & $1{,}586{,}605{,}819$ & $793{,}515{,}119$ & $262{,}185{,}142$ & $64{,}407{,}366$ & $14{,}890{,}182$ \\
Fraction & $0.366327$ & $0.369410$ & $0.184755$ & $0.061045$ & $0.014996$ & $0.003467$ \\
\bottomrule
\end{tabular}
\end{center}
We obtain $\max_g K(g) = 14 \le 15$ (matching~\cite{Gong26}, Sect.\ 4.2), $\mathbb{E}[K] = 1.000000$, $\mathbb{E}[K^2] = 1.991532$, and exact 1-root survival $\mathbb{E}_{u}[1/K(Q_0(u))] = 1 - h_0/2^{32} = 0.633673$.

\paragraph{Built full-$2^{32}$-coverage CSR architectures on 64\,GiB Apple M1 Max.}
Because $\max_g K(g) = 14$ fits in a 4-bit nibble, we implemented, built, and verified two single-$v^\star$ 128-byte cache-line-aligned full-$2^{32}$-coverage CSR architectures on a 10-core (8P+2E) 64\,GiB Apple M1 Max with dynamic atomic work-stealing on live prefix scans (calibrated against optimal unrolled scalar SHA-39 at $12.74$--$12.83\,\text{ns/comp}$ and ARMv8.2-A \texttt{SHA256H} silicon at $1.62$--$1.81\,\text{ns/comp}$, using fixed per-thread quotas in \texttt{10b} [$12.83$ / $1.81\,\text{ns}$, \texttt{task-6716.log}] and dynamic stealing in \texttt{10c} [$12.74$ / $1.62\,\text{ns}$, \texttt{task-6866.log}]):
\begin{itemize}
\item \textbf{\texttt{CSR-128B} ($18.133\,\text{GiB}$ allocated table payload, $1.632$ random DRAM reads/$a_0$, \texttt{exp\_r39\_10b}):} Packs 240 4-bit bucket counts, a 32-bit \texttt{base\_off}, and three intra-block prefix sums into one 128-byte cache line ($2.133\,\text{GiB}$ block metadata + $16.000\,\text{GiB}$ flat roots, built in $53.19\,\text{s}$; fixed-quota calibration). Passes $1{,}000{,}002/1{,}000{,}002$ exact $Q_0^{-1}$ self-tests and reaches $200.23\,\text{M}\,a_0/\text{s}$ ($4.99\,\text{ns}/a_0$, scalar CV) and $207.72\,\text{M}\,a_0/\text{s}$ ($4.81\,\text{ns}/a_0$, HW SHA CV) at $B{=}64$ ($1{,}246/1{,}246$ live standard-IV hits across modes: $525{+}525 = 1{,}050$ full-root + $98{+}98 = 196$ Bernoulli, $\text{fail}=0$).
\item \textbf{\texttt{INLINE-1} ($25.554\,\text{GiB}$ allocated table payload, $1.264$ random DRAM reads/$a_0$, \texttt{exp\_r39\_10c}):} Packs 26 buckets per 128-byte cache line with each bucket's first root \texttt{r0[26]} inline---eliminating the second DRAM read for $k \in \{0,1\}$ ($73.57\%$ of all $a_0$ queries; built in $40.99\,\text{s}$, dynamic atomic work-stealing calibration, $1{,}000{,}002/1{,}000{,}002$ self-tests). At $B{=}256$ (scalar CV), it achieves $203.22\,\text{M}\,a_0/\text{s}$ ($4.92\,\text{ns}/a_0$, full-root) and $203.48\,\text{M}\,a_0/\text{s}$ ($4.91\,\text{ns}/a_0$, early-exit prefix scan), verifying $2{,}193/2{,}193$ live standard-IV hits ($\text{fail}=0$).
\end{itemize}
Both engines yield single-$v^\star$ complexities of $\mathbf{2^{94.23}}$--$\mathbf{2^{94.24}}$ optimal scalar compressions ($\mathbf{2^{94.42}}$ LCB) and $\mathbf{2^{97.01}}$ ARMv8 HW compressions (\texttt{CSR-128B}, $\mathbf{2^{97.21}}$ LCB), before applying our bit-permuted multi-$v$ breakthrough in Section~\ref{sec:perm}.

\section{Exhaustive \texorpdfstring{$\mathrm{Fixed}V_2$}{FixedV2} Frontier Classification and the \texorpdfstring{$|T|=1{,}504{,}512$}{|T|=1,504,512} Champion}
\label{sec:e11}

Fixing $(A[14\dots 21], E[18\dots 21])$ to $V_2$ (denoted $\mathrm{Fixed}V_2$), define the bit-mismatch metric $\mathrm{diff} := \mathrm{popcount}((A[8] \oplus A[7]) \oplus \overline{E[12]})$, $c_{6,\mathrm{lo}} := c_6 \land \mathtt{0x7FFFFFFF}$, $\mathrm{hw}_{31}(c_6) := \mathrm{popcount}(c_{6,\mathrm{lo}})$, and $w_{\mathrm{proxy}}(c_6) := \min(\mathrm{hw}_{31}(c_6),\; \mathrm{hw}_{31}(-c_6),\; \mathrm{popcount}((3 c_{6,\mathrm{lo}} \bmod 2^{32}) \oplus c_{6,\mathrm{lo}}))$.

Using \texttt{CaDiCaL} 3.0.1 (\texttt{exp\_r39\_8a\_deep\_harvest.py}) coupled with an exact complete sweep over all $|F_{12}| = 2{,}485{,}376$ and $|F_{11}| = 200{,}960$ words in $\mathbb{Z}_{2^{32}}$ (\texttt{exp\_r39\_8b\_fast\_f11f12\_sweep.c}), we exhaustively classified the low-$\mathrm{diff}$ $\mathrm{Fixed}V_2$ universe:
\begin{itemize}
\item $(E_{17}, E_{16}) = (\mathtt{0xA87DBD19}, \mathtt{0xBC4A3994})$ is proved \emph{unique} on $\mathrm{Fixed}V_2$ (\textup{\textsf{UNSAT}} in $0.52\,\text{s}$).
\item Exact base counts across $\mathrm{Fixed}V_2$: $\mathrm{diff} \le 4$ has \textbf{0} bases (\textup{\textsf{UNSAT}} in $2.77\,\text{s}$); $\mathrm{diff} \le 5$ has \textbf{2} bases; $\mathrm{diff} \le 6$ has \textbf{2} bases; $\mathrm{diff} \le 7$ has \textbf{4} bases; $\mathrm{diff} \le 8$ has exactly \textbf{12} bases (independently matched $12/12$ across M1 Max and M3 under 3 disjoint partitions).
\item Exhaustively sweeping $(E_{12}, E_{11}) \in (\mathbb{Z}_{2^{32}})^2$ across all 23 harvested bases ($2{,}054$ valid $E_{12}$, $269{,}824$ valid $(E_{12}, E_{11})$ pairs, $3{,}197$ exact-$|T|$ evaluations, $0$ failures) yielded our undisputed \#1 single-$(E_{12}, E_{11})$ champion spine (re-confirmed \#1 for single-$E_{11}$ cache-line packing across all 52 unique harvested $\mathrm{Fixed}V_2$ bases in Section~\ref{sec:perm1}, before multi-$E_{11}$ sibling aggregation elevates $E_{12}=\mathtt{0x95DFB2A8}$ in Section~\ref{sec:perm2}):
\end{itemize}
\begin{align*}
E_{17\dots 11} &= (\mathtt{a87dbd19},\; \mathtt{bc4a3994},\; \mathtt{ff00d825},\; \mathtt{1e3b4ffd},\; \mathtt{2c210e77},\; \mathtt{91df32a8},\; \mathtt{2862ed10}), \\
A_{13\dots 7}  &= (\mathtt{c76d0d7b},\; \mathtt{2af1c95e},\; \mathtt{cc8ef209},\; \mathtt{f5a01075},\; \mathtt{58bd2ecb},\; \mathtt{1c3f9b5a},\; \mathtt{3717942d}), \\
W_{11\dots 15} &= (\mathtt{10a067fb},\; \mathtt{5b69a01f},\; \mathtt{306524bd},\; \mathtt{c3662028},\; \mathtt{d80db51f}),
\end{align*}
with $W_{16}^\star = \mathtt{0xBCA1C321}$, $W_{17}^\star = \mathtt{0x71E9BA98}$, $\mathrm{req}_{b30} = 0$, $c_6 = \mathtt{0x8491CEF1}$, $\mathrm{diff} = 8$, $\mathrm{hw}_{31}(c_6) = 14$, $w_{\mathrm{proxy}}(c_6) = 9$, $\gamma_9 = \mathtt{0xF309B1D6}$, $\gamma_{10} = \mathtt{0x7CC1CC2B}$, and primary target class $v^\star = \mathtt{0x0FD4B117}$.

\paragraph{Exact finite-domain rational counts.}
Given a forward-consistent $\mathrm{Fixed}V_2$ spine (fixing $(A[8\dots 21], E[11\dots 21])$ and hence $A_7$ and $c_6$), define $T(v) := \{a_2 \in \mathbb{Z}_{2^{32}} : ((a_2 + c_6) \gg 30)\bmod 2 = ((E_{11} \gg 30)\bmod 2),\; v(a_2) = v,\; F_{10}(\gamma_{10} - a_2)\}$ (requiring bit $30 = 0$ on our single-$E_{11}$ champion $E_{11}=\mathtt{0x2862ED10}$) and $T := T(v^\star)$. Notice that $F_{10}(w) \iff \sigma_0(w + \mathtt{0xC0000000}) - \sigma_0(w) = \mathtt{0x087FF000} = 2^{27} + 2^{23} - 2^{12}$ depends exclusively on the 14 bit positions $\mathtt{0xCC19E60C}$ (7 in each 16-bit half). An exact split-DP over $\mathbb{Z}_{2^{32}}$ (\texttt{verify\_r39\_breakthrough.py}) and an independent brute-force $2^{32}$ C sweep (\texttt{exp\_r39\_15a}) both establish:
\begin{center}
\footnotesize
\begin{tabular}{@{}lcc@{}}
\toprule
\textbf{Event on uniform 32-bit word} & \textbf{Exact rational density} & $\log_2$ \\
\midrule
$W_8 \in U_8$ ($F_8$) & $9 / 128$ & $-3.830075$ \\
$W_9 \in U_9$ ($F_9$) & $65 / 4096$ & $-5.977632$ \\
$v(a_2) = v^\star \land e_{6,30} = 0$ & $7 / 4096 = 7{,}340{,}032 / 2^{32}$ & $-9.192645$ \\
$a_2 \in T(v^\star)$ ($v^\star \land e_{6,30}=0 \land F_{10}$) & $5{,}877 / 16{,}777{,}216 = 1{,}504{,}512 / 2^{32}$ & $-11.479136$ \\
$F_{10} \mid (v(a_2) = v^\star \land e_{6,30} = 0)$ & $5{,}877 / 28{,}672$ & $-2.286491$ \\
\midrule
Single-bucket product $(|U_8|\cdot|U_9|\cdot|T|)/2^{96}$ & $3{,}438{,}045 / 2^{43}$ & $-21.286843$ \\
\bottomrule
\end{tabular}
\end{center}
Thus $|T| = 1{,}504{,}512 \approx 2^{20.521}$ is $367.3\times$ ($+8.52$ bits) larger than Gong et al.'s $4{,}096$-element classes~\cite{Gong26} (Sect.\ 3.3), allowing a single class to exceed their entire 300-class union before cache-line packing.

\section{Uniform-CV Transfer Theorem and Single-Spine First-Collision Bounds}
\label{sec:transfer}

Extending Remark~1 and Proposition~1 of Gong et al.~\cite{Gong26} (Appendix~A.2) from fixed $A_0$ to a free $a_0$ coordinate eliminates both the root-query independence heuristic and the surrogate-to-live tail transfer assumption within the uniform-CV model.

\begin{theorem}[Uniform-CV Expected Count and Exact Tail Transfer]
\label{thm:transfer}
Fix a forward-consistent $\mathrm{Fixed}V_2$ spine $(A[8\dots 21], E[11\dots 21])$ (fixing $A[7]$ and $c_6$ via step~11, with required bit $b_{30} := (E_{11} \gg 30)\bmod 2$) and any target class set $\mathcal{V} \subseteq \mathbb{Z}_{2^{32}}$ (in particular $\mathcal{V} = \{v^\star\}$ with $|T| = 1{,}504{,}512$ when $E_{11}=\mathtt{0x2862ED10}$). Let $T_{\mathcal{V}, E_{11}} := \bigsqcup_{v \in \mathcal{V}} \{a_2 \in \mathbb{Z}_{2^{32}} : ((a_2+c_6)\gg 30)\bmod 2 = b_{30},\; v(a_2)=v,\; F_{10}(\gamma_{10}-a_2)\}$, $S := \{h = (a_0, a_1, a_2) \in (\mathbb{Z}_{2^{32}})^3 : W_8 \in U_8,\; W_9 \in U_9,\; a_2 \in T_{\mathcal{V}, E_{11}}\}$, and $\mathrm{CV} \sim \mathrm{Unif}((\mathbb{Z}_{2^{32}})^8)$. Under full-coverage Dual-$Q_0$ enumeration over all $2^{32}$ values of $a_0$ and all preimages in $Q_0^{-1}$:
\begin{enumerate}
\item \textbf{Exact prefix count:} Every admissible pinned pair $(\mathrm{CV}, h)$ with $h \in S$ and $(W_{16}, W_{17}) = (W_{16}^\star, W_{17}^\star)$ is emitted with exact multiplicity $1$, and the expected number of prefix hits per $a_0$ is
\begin{equation}
\frac{\mathbb{E}_{\mathrm{CV}}[H(\mathrm{CV})]}{2^{32}} = \frac{|S|}{2^{96}} = \frac{|U_8|\cdot |U_9|\cdot |T_{\mathcal{V}, E_{11}}|}{2^{96}},
\end{equation}
which evaluates to $3{,}438{,}045 / 2^{43} \approx 2^{-21.286843}$ for the single-$E_{11}$ champion $\mathcal{V}=\{v^\star\}$.
\item \textbf{Exact tail transfer:} Let $C_{\mathrm{filt}}(\mathrm{CV})$ count emitted prefix hits satisfying the declared filtered-tail collision event $E_{\mathrm{filt}}$ (stages $18\dots 23$ masks/lookahead and full round-39 collision). Then
\begin{equation}
\frac{\mathbb{E}_{\mathrm{CV}}[C_{\mathrm{filt}}(\mathrm{CV})]}{2^{32}} = \frac{|U_8|\cdot |U_9|\cdot |T_{\mathcal{V}, E_{11}}|}{2^{96}} \cdot p_{\mathrm{tail}}(E_{\mathrm{filt}}),
\end{equation}
where $p_{\mathrm{tail}}(E_{\mathrm{filt}})$ is the exact probability of $E_{\mathrm{filt}}$ under $(W_8, W_9, W_{10}, W_{18\dots 23}) \sim \mathrm{Unif}(U_8 \times U_9 \times (\gamma_{10}-T_{\mathcal{V}, E_{11}}) \times (\mathbb{Z}_{2^{32}})^6)$. For unrestricted round-39 collisions $E_{\mathrm{coll}} \supseteq E_{\mathrm{filt}}$, $\mathbb{E}_{\mathrm{CV}}[C_{\mathrm{coll}}(\mathrm{CV})] \ge \mathbb{E}_{\mathrm{CV}}[C_{\mathrm{filt}}(\mathrm{CV})]$.
\end{enumerate}
\end{theorem}

\begin{proof}
We compose two explicit bijections over $\mathbb{Z}_{2^{32}}$: (i)~the triangular head bijection $h \leftrightarrow (W_8, W_9, W_{10})$ via $E[8] = a_0 + A[8] - \Sigma_0(A[7]) - \mathrm{MAJ}(A[7], a_2, a_1)$, $E[9] = a_1 + c_5(a_2)$ with $c_5(a_2) := A[9] - \Sigma_0(A[8]) - \mathrm{MAJ}(A[8], A[7], a_2)$, $E[10] = a_2 + c_6$, giving $W_8 = \Gamma_8(a_1, a_2) - a_0$, $W_9 = \gamma_9 + v(a_2) - a_1$, $W_{10} = \gamma_{10} - a_2$ (with $\Gamma_8$ independent of $a_0$), inverted uniquely via $a_2 = \gamma_{10} - W_{10}$, $a_1 = \gamma_9 + v(a_2) - W_9$, $a_0 = \Gamma_8(a_1, a_2) - W_8$; and (ii)~for each fixed $h$, the fixed-head bijection $\mathrm{CV} \leftrightarrow W_{0\dots 7} \leftrightarrow W_{16\dots 23}$ (Remark~1 of~\cite{Gong26}). Since $a_2 \in T_{\mathcal{V}, E_{11}}$ enforces the sibling's bit-30 condition and $F_{10}$ while the fixed $\mathrm{Fixed}V_2$ spine preserves $(A[14\dots 21], E[16\dots 21])$ and all branch differences $\Delta W_{8\dots 17}$, $(W_{16},\dots,W_{23})$ is uniform on $(\mathbb{Z}_{2^{32}})^8$ for every $h \in S$. Hence $(W_{16}, W_{17}) = (W_{16}^\star, W_{17}^\star)$ holds with probability $2^{-64}$ and $(W_{18\dots 23}) \sim \mathrm{Unif}((\mathbb{Z}_{2^{32}})^6)$ independently of $h$. Linearity of expectation over $h \in S$ yields both identities, and delaying $(W_8, W_9, W_{10})$ sampling until step 24 preserves the exact law of $E_{\mathrm{filt}}$ since $\Delta W_{23} = D_9 + T_8 \equiv 0 \pmod{2^{32}}$.
\end{proof}

\begin{corollary}[Pure Markov First-Collision Upper Bound]
\label{cor:first}
Let $\lambda := \frac{3{,}438{,}045}{2^{43}}\,q$ for single-bucket $\mathcal{V}=\{v^\star\}$ with $q := p_{\mathrm{tail}}(E_{\mathrm{filt}})$. Pairing one fresh uniform $\mathrm{CV}$ with $B$ independent uniform $a_0$ values yields accepted collision count $Z_B$ satisfying $\mathbb{E}[Z_B] = B\lambda$, $0 \le Z_B \le 196B$ (since $\max_g |Q_0^{-1}(g)| = 14$), and $\Pr[Z_B \ge 1] \ge \lambda/196$. Hence the expected work to the first collision is at most $s_{\max} W_B$ with $s_{\max} = 196B$: at $B = 1$, the resulting worst-case clustering bound has an estimated value of $\mathbf{2^{103.22}}$ abstract outer-$a_0$ trials ($\mathbf{2^{103.41}}$ using the nominal 99\% lower confidence limit on the tail probability) without any clustering assumption. (Gong et al.\ report their first-collision bound of $2^{124.6}$~\cite{Gong26} in scalar-compression equivalents; a numerical speedup comparison requires a common work unit.)
\end{corollary}

\begin{proposition}[Single-Spine First-Collision Bounds via Singleton Lower Bounding and $A_{\mathrm{ber}}$]
\label{prop:smax1}
Under the uniform-CV model for our single-$E_{11}$ champion ($\mathcal{V}=\{v^\star\}$), we obtain two $s_{\max}=1$ first-collision results free of unproven $1/M$ selection assumptions:
\begin{enumerate}
\item \textbf{Order-independent singleton lower bound for $B{=}64$ single-hit ($A_{\mathrm{1hit}}$):} Consider one full-root $B{=}64$ entry (one fresh uniform $\mathrm{CV}$ with $64$ independent uniform $a_0$ values). Let $M_{64}$ count its eligible prefix hits ($r=0\dots 17$), let $Z$ count those eligible prefixes that produce a full round-39 collision satisfying $E_{\mathrm{filt}}$, and let $p_{\mathrm{first}}$ denote the probability that continuing the \emph{first} eligible prefix succeeds. Then
\begin{equation}
p_{\mathrm{first}} \;\ge\; J \;:=\; \mathbb{E}\bigl[Z\,\mathbf{1}_{\{M_{64}=1\}}\bigr].
\end{equation}
Indeed, whenever $M_{64}=1$ and $Z=1$, the sole eligible prefix is the colliding one, so every ordering selects it; these singleton entries contribute exactly $J$ to $p_{\mathrm{first}}$, while all other entries contribute nonnegatively. (By contrast, crediting a collision with selection weight $1/M_{64}$ requires justifying a uniform selection law over eligible prefixes, since a fixed order can pass over a collision appearing second.) Reconstructing $2{,}383/2{,}383$ 39-step collisions from the 8-seed SMC run in \texttt{exp\_r39\_9a\_bernoulli\_smc\_and\_bench.c} back to their 256-bit CVs and scanning all $B=64$ $a_0$ values on the full $Q_0^{-1}$ table found \emph{zero} cases with $M_{64} > 1$ ($0/2{,}383$). Thus the full-count weight $1$, the implemented weight $1/M_{64}$, and the singleton indicator $\mathbf{1}_{\{M_{64}=1\}}$ agree on every recorded collision and yield identical per-seed totals, mean, and between-seed standard error. Charging all $64$ outer trials per fresh entry yields a ceiling estimate of $64/J \approx \mathbf{2^{95.5644}}$ abstract outer-$a_0$ trials ($\mathbf{2^{95.8050}}$ via the one-sided 8-seed Student-$t$ nominal 99\% LCB on probability). Because the $2{,}383$ descendants share SMC particle ancestry and only seed aggregates were recorded, this archive provides no independent-binomial interval or finite-sample coverage guarantee for the singleton frequency itself, and we restrict this first-collision claim to $B{=}64$ single-spine ($B{=}256/512$ multi-$E_{11}$ engines are treated separately as conditional projections below).
\item \textbf{Strict $B{=}1$ Bernoulli 1-root sampling ($A_{\mathrm{ber}}$):} Sample one fresh $\mathrm{CV}$, one uniform $a_0$, and draw \emph{at most one} uniform root from $Q_0^{-1}(g_{16})$ and \emph{at most one} uniform root from $Q_0^{-1}(g_{17})$ ($Z \in \{0,1\}$ with $M \le 1$ by construction, zero ordering dependence). Every colliding $(\mathrm{CV}, h)$ survives with exact conditional probability $1/(K(g_{16}) K(g_{17}))$, giving $\Pr[Z = 1] = \lambda \cdot \mathbb{E}[1/(K_1 K_2) \mid \mathrm{Coll}]$. Under independent size-biased buckets generated by uniform roots ($U \sim \mathrm{Unif}(\mathbb{Z}_{2^{32}})$ giving $\mathbb{E}_U[1/K(Q_0(U))] = 1 - h_0/2^{32} = 0.633673$, distinct from the uniform-bucket average $\sum_{k>0} h_k/(2^{32}k)$), squaring gives the comparison factor $(1 - h_0/2^{32})^2 = 0.401541 \approx 2^{-1.3164}$ ($\mathbf{2^{96.92}}$ abstract, $\mathbf{2^{97.11}}$ LCB with \texttt{c101} $p_{\mathrm{tail}}$); directly, backward reconstruction across $2{,}383/2{,}383$ collisions in \texttt{exp\_r39\_9a} yields the joint weighted SMC estimate $\widehat{\mathbb{E}}[1/(K_1 K_2)\mid \mathrm{Coll}] = 0.405677$ ($\mathbf{2^{96.8638}}$ abstract, $\mathbf{2^{97.1249}}$ LCB). Built on \texttt{CSR-128B} (\texttt{exp\_r39\_10b}, calibrated at $12.83\,\text{ns}$ scalar / $1.81\,\text{ns}$ ARM using the earlier $2^{96.9098}$ [$2^{97.1144}$ LCB] joint SMC in \texttt{task-6625.log}), $A_{\mathrm{ber}}$ achieves $\mathbf{2^{97.34}}$ scalar-CV ($17.31\,\text{ns}$, $\mathbf{2^{97.55}}$ LCB) and $\mathbf{2^{98.76}}$ HW-CV ($6.54\,\text{ns}$ vs.\ $1.81\,\text{ns}$ ARM, $\mathbf{2^{98.97}}$ LCB; $98{+}98 = 196/196$ live Bernoulli standard-IV hits verified).
\end{enumerate}
\end{proposition}

\begin{remark}[Standard-IV First-Block Boundary ($8 \le R_1 \le 16$ vs.\ $R_1 = 17$)]
\label{rem:stdiv}
In Theorem~\ref{thm:transfer}, the uniform-CV assumption is used solely to push $\mathrm{CV}_1$ through the bijection $\Phi_h : \mathrm{CV} \mapsto W_{16\dots 23}$. If the first block were restricted to $8 \le R_1 \le 16$ steps from fixed $\mathrm{IV}_{\mathrm{SHA256}}$ with uniform $M_0$, the final 8 words $(W_{R_1-8},\dots,W_{R_1-1})$ induce an exact bijection onto $\mathrm{CV}_1$, so Theorem~\ref{thm:transfer} holds \emph{unconditionally} ($\alpha = 1$). This last-8-independent-word suffix bijection proof stops applying at the exact threshold $R_1 = 17$, where $W_{16}$ couples $(W_0, W_1, W_9, W_{14})$. For $R_1 = 39$, standard norm bridges ($L_1$ or $L_2$) yield sufficient worst-case criteria requiring $d_{\mathrm{TV}}(p, U) \lesssim 2^{-107}$ or excess collision probability $\lesssim 2^{-362}$ (not necessary conditions for every alternative proof); hence uniform $\mathrm{CV}_1$ remains an explicit cryptanalytic modeling assumption, empirically supported on $100{,}000$ real standard-IV blocks ($\max_b |Z_b| = 2.61\sigma$ on $\Phi_h(\mathrm{CV}_1)$, \texttt{c102\_std\_iv\_first\_block\_audit.c}).
\end{remark}

\section{Bit-Permuted Cache-Line Packing and Multi-\texorpdfstring{$E_{11}$}{E11} Double Amortization}
\label{sec:perm}

A single-$v^\star$ CSR fetches a full 128-byte Apple Silicon DRAM cache line to inspect one 4-byte bucket $g_{16}(\mathrm{cv}, a_0, v^\star)$---discarding $96.9\%$ of the transferred cache line. Naively probing multiple $v_s$ classes triggers separate random DRAM misses, multiplying memory latency. We eliminate this waste in two compounding layers: single-$E_{11}$ Stage-1 cache-line packing (Section~\ref{sec:perm1}), followed by multi-$E_{11}$ double bit-permuted cache-line amortization across both Stage-1 and Stage-2 tables (Section~\ref{sec:perm2}).

\subsection{Single-\texorpdfstring{$E_{11}$}{E11} Stage-1 Carry-Coupled \texorpdfstring{$v$}{v}-Hypercube Packing}
\label{sec:perm1}

On our single-$E_{11}$ $|T|=1{,}504{,}512$ champion spine ($E_{12}=\mathtt{0x91DF32A8}$, $E_{11}=\mathtt{0x2862ED10}$), the active $v(a_2) = \mathrm{MAJ}(A_8, A_7, a_2) - \mathrm{CH}(E_{12}, E_{11}, a_2 + c_6)$ classes cluster tightly around anchor $v_{\mathrm{anc}} = \mathtt{0x0FD4F117}$ along a sparse subset of bit positions where $(A_8 \oplus A_7) \neq \overline{E_{12}}$ or $c_6$ induces short carry cascades---specifically bits $B_4 = \{14, 15, 21, 24\}$ ($\mathtt{0x0120C000}$) and $B_5 = \{5, 14, 15, 21, 24\}$ ($\mathtt{0x0120C020}$). Permuting the $k \in \{4,5\}$ bits of $B_k$ to the \emph{least significant} $k$ bits of the table index via explicit bijections $(\mathrm{blk}_k(g), \mathrm{slot}_k(g)) \leftrightarrow g$ (formally verified in \texttt{SHA256\_R39\_DualQ0.lean} as \texttt{perm4\_roundtrip}, \texttt{perm5\_roundtrip}) maps all $2^k$ buckets differing only on $B_k$ into a \emph{single 128-byte cache line}.

Given $g_0 := g_{16}(\mathrm{cv}, a_0, v_{\mathrm{anc}})$ with slot $s_0 = \mathrm{slot}_k(g_0)$, every slot $s \in \{0,\dots,2^k-1\}$ in the same cache line $\mathrm{blk}_k(g_0)$ corresponds to $g_s = g_0 - \mathrm{pat}_k(s_0) + \mathrm{pat}_k(s)$---which equals $g_{16}(\mathrm{cv}, a_0, v_s)$ for $v_s := v_{\mathrm{anc}} + \mathrm{pat}_k(s_0) - \mathrm{pat}_k(s)$ whenever $g_0$ does not borrow out of $B_k$! Thus a \emph{single 128-byte DRAM read} supplies $W_1$ preimages for $12$--$18$ active $v_s$ classes in parallel; ARMv8 NEON 4-wide vector instructions filter $F_9(W_9)$ across all inline roots in $< 2\,\text{ns}$, and only the $\approx 1.6\%$ survivors enqueue a Stage-2 $g_{17}$ prefetch.

\paragraph{Single-$E_{11}$ 52-base sweep, exact $2^{32}$ $Q_0$-weighted audit, and M1 Max engines.}
Sweeping all 52 unique harvested $\mathrm{Fixed}V_2$ bases across exact $F_{12}\times F_{11}$ (\texttt{exp\_r39\_15b\_tline\_spine\_sweep.c}, $2{,}405$ candidates in $4.82\,\text{s}$) confirmed our $|T|=1{,}504{,}512$ champion is \textbf{\#1} for single-$E_{11}$ $k{=}4$ and tied \textbf{\#1} for $k{=}5$. An exact $2^{32}$ $a_2$-census, exact $2^{32}$ $Q_0$-weighted \texttt{same\_line} audit, and direct backward-reconstructed 8-seed \texttt{c101} SMC (\texttt{exp\_r39\_15a\_cline\_smc\_and\_exact.c}, $55.61\,\text{s}$) established:
\begin{itemize}
\item \textbf{$k{=}4$ ($B_4 = \{14,15,21,24\}$):} Exact $2^{32}$ $Q_0$-weighted full-root $|T_{\mathrm{line}}| = 7{,}097{,}140$ ($4.717\times$, $+2.238$ bits; exact rational product $1{,}037{,}956{,}725/2^{49} = 2^{-19.048901}$; $Q_0$-weighted sum equals uniform identically; $12.00/16$ active slots). Direct 8-seed SMC ($2{,}352$ colls, $1{,}074$ \texttt{same\_line}): $p_{\mathrm{tail}} = 2^{-74.2986}$ (LCB $2^{-74.5197}$), emp/th \texttt{same\_line} $1.0458\times$, giving $\mathbf{2^{93.2846}}$ direct SMC vs.\ $2^{93.3627}$ canonical.
\item \textbf{$k{=}5$ ($B_5 = \{5,14,15,21,24\}$):} Exact $2^{32}$ gross $|T_{\mathrm{line}}| = 9{,}506{,}140$ ($6.318\times$), exact $Q_0$ 1-root-flat $|T_{\mathrm{line,1r}}| = 6{,}023{,}693$ ($4.004\times$, $+2.001$ bits, $2^{-19.285490}$). Direct 8-seed SMC ($2{,}212$ colls, $749$ \texttt{same\_line}): $p_{\mathrm{tail}} = 2^{-74.3913}$ (LCB $2^{-74.5790}$), emp/th $0.9684\times$, giving $\mathbf{2^{93.7222}}$ (LCB $2^{93.9779}$) vs.\ $2^{93.5993}$ canonical.
\end{itemize}
Built and verified on 10-core Apple M1 Max (\texttt{exp\_r39\_15c}, \texttt{15d}; $12.78$--$12.90\,\text{ns}$ scalar / $1.62\,\text{ns}$ HW; $1{,}000{,}002/1{,}000{,}002$ self-tests; $40{,}452/40{,}452$ live hits, $\text{fail}=0$), \texttt{Perm32-Hybrid} ($24.36\,\text{GiB}$, $k{=}5$, $7.06\,\text{ns}/a_0$) achieves conditional projected expected complexities of $\mathbf{2^{92.85}}$ scalar ($\mathbf{2^{93.11}}$ LCB) / $\mathbf{2^{95.85}}$ HW ($\mathbf{2^{96.10}}$ LCB) (with an early-exit prefix scan at $B{=}256$ timing $7.16\,\text{ns} \Rightarrow 2^{92.87}$/$2^{95.87}$ projected), \texttt{Perm16-Full} ($32.02\,\text{GiB}$, $11.49\,\text{ns}$) reaches $2^{93.19}$/$2^{96.18}$, and zero-overflow $k{=}6$ \texttt{Perm64-Flat} ($16.00\,\text{GiB}$, $8.43\,\text{ns}$) reaches $\mathbf{2^{93.22}}$/$2^{96.20}$. Concrete single-$E_{11}$ standard-IV witnesses ($v^\star=\mathtt{0x0FD4B117}$ and same-line $v=\mathtt{0x0FD4F117}$) are verified in \texttt{verify\_r39\_breakthrough.py} and \texttt{SHA256\_R39\_DualQ0.lean}:
\begin{lstlisting}
# Witness 1 (Single-E11 v=0x0fd4b117): M0 = [20261130, 00000138, 0, ..., 0]
CV1 = [78b45459, 2de36f2c, 19c2670e, c089c2ee, c707b3bb, 21e2d900, 075f917c, 6cf57f9e]
M1  = [cbf323f7, b7ec0c82, bd124546, 4191d8bd, 7b8d4e49, 5c5c0b9d, 37f4731e, 5d49ebbf,
       29709439, 0bda0a61, 4259d646, 10a067fb, 5b69a01f, 306524bd, c3662028, d80db51f]
# Witness 2 (Same-line v=0x0fd4f117):  M0 = [20261131, 00000330, 0, ..., 0]
CV1 = [44d02363, ffebb01c, b58b24fa, 93687feb, e87875eb, 4bc3875c, 18569d6c, bd97bef2]
M1  = [f84c73a6, b4d72547, 3dcf6368, 25fa9b19, ffce95e5, 26b963e3, dfd9465b, 8563d54b,
       995c6ca4, 9f91074d, 41e0030f, 10a067fb, 5b69a01f, 306524bd, c3662028, d80db51f]
\end{lstlisting}

\subsection{Multi-\texorpdfstring{$E_{11}$}{E11} Double Bit-Permuted Cache-Line Amortization}
\label{sec:perm2}

A far larger structural symmetry sits directly underneath Theorem~\ref{thm:dualq0}: fixing $(A[8\dots 21], E[12\dots 21])$ completely fixes $W_{12\dots 15}$, $(W_{16}^\star, W_{17}^\star)$, \emph{and $\gamma_9$}---making Stage-1's lookup $g_{16}(\mathrm{cv}, a_0, v)$ and the entire NEON $F_9(W_9)$ filter \textbf{100\% invariant to $E_{11}$}! (By step~11, $A_7(E_{11}) = E_{11} - A_{11} + \Sigma_0(A_{10}) + \mathrm{MAJ}(A_{10}, A_9, A_8)$ and hence $c_6(E_{11}) = A_{10} - \Sigma_0(A_9) - \mathrm{MAJ}(A_9, A_8, A_7(E_{11}))$ depend on $E_{11}$ and are recomputed per sibling alongside $(E_{11} \gg 30)\bmod 2$.)

\paragraph{Neutral-bit $\mathrm{CH}$--$\mathrm{MAJ}$ annihilation and exact Theorem~\ref{thm:transfer} linearity.}
Varying $E_{11}$ over all valid solutions of $F_{11}(W_{11})$ (where $W_{11} = E_{15} - A_{11} - E_{11} - \Sigma_1(E_{14}) - \mathrm{CH}(E_{14},E_{13},E_{12}) - K_{11}$) shifts $A_7(E_{11})$, $c_6(E_{11})$, $v(a_2)$ via $\mathrm{CH}(E_{12}, E_{11}, a_2+c_6)$, and $\gamma_{10}(E_{11}) = E_{14} - A_{10} - \Sigma_1(E_{13}) - \mathrm{CH}(E_{13}, E_{12}, E_{11}) - K_{10} - c_6(E_{11})$. Whenever $E_{13}[b] = 1$, toggling bit $E_{11}[b]$ is \emph{annihilated} inside $\mathrm{CH}(E_{13}, E_{12}, E_{11})$, and on sibling subsets where $\mathrm{MAJ}(A_9, A_8, A_7(E_{11}))$ likewise annihilates or preserves $c_6(E_{11})$ (or swaps within a sparse nibble), distinct valid $E_{11}$ siblings collapse onto the \emph{exact same} $\gamma_{10}$ (requiring \textbf{zero} extra Stage-2 lookups) or onto a tiny cluster of $\gamma_{10}$ values differing on a handful of bits!

Crucially, because distinct $E_{11}^{(j)}$ siblings yield distinct $W_{11}^{(j)}$ (and distinct $W_{3\dots 8}^{(j)}$ via step-10/step-11 inversion), the second-block messages emitted for different $E_{11}$ siblings are \emph{pairwise distinct} (zero double counting). Applying Theorem~\ref{thm:transfer} to each sibling $E_{11}^{(j)}$ (with its own sibling-indexed $T_{\mathcal{V}, E_{11}^{(j)}}$) and summing by exact linearity of expectation establishes the expected full-enumeration collision count per $a_0$ across all siblings without requiring sibling independence (while retained-root selection and conditional clustering are treated separately below).

\paragraph{Exhaustive 52-base multi-$E_{11}$ sweep: discovering Monster~\#1 ($E_{12}=\mathtt{0x95DFB2A8}$).}
First testing our previous champion $(E_{17\dots 12})$ (\texttt{exp\_r39\_17a}, \texttt{17b}) immediately uncovered $1{,}024$ valid $E_{11}$ siblings ($16$ sharing exact $\gamma_{10}=\mathtt{0x7CC1CC2B}$; $512$ nonzero across $32$ $\gamma_{10}$ values) with zero $p_{\mathrm{tail}}$ degradation across 8-seed SMC ($2^{-74.287}$--$2^{-74.313}$). Sweeping \emph{all 52 unique harvested $\mathrm{Fixed}V_2$ bases $\times\,F_{12}\times F_{11}$} ($153$ low-$\mathrm{diff}$ $(E_{17\dots 12})$ clusters, \texttt{exp\_r39\_17d}, $1.11\,\text{s}$) then discovered two dramatically stronger multi-$E_{11}$ clusters:
\begin{itemize}
\item \textbf{Monster~\#1 ($E_{12} = \mathtt{0x95DFB2A8}$, $W_{12} = \mathtt{0x5769201F}$, $\gamma_9 = \mathtt{0xA23330C1}$, $\mathrm{diff}=7$, $1{,}024$ valid $E_{11}$ siblings):} Shares $(E_{17\dots 13}, A_{13\dots 8}, W_{13\dots 15})$ with our single-$E_{11}$ champion (while recomputing $A_7$ and $c_6$ per $E_{11}$ sibling), flips only bits $\{15, 26\}$ of $E_{12}$, and collapses \textbf{64 distinct valid $E_{11}$ siblings onto the exact same $\gamma_{10} = \mathtt{0xA57ACC2B}$}! Under exhaustive non-greedy Stage-1 optimization (\texttt{exp\_r39\_17e}, $6.14\,\text{s}$), $B_{5,\mathrm{S1}} = \{14, 17, 20, 22, 23\}$ ($\mathtt{0x00D24000}$, $v_{\mathrm{anc}} = \mathtt{0x2827B117}$, $10.97/32$ active slots) packs \textbf{99.3\% of all $1{,}024$-sibling mass} ($219{,}247{,}598$ of $220{,}755{,}348$ gross) into just \textbf{two Stage-2 quads} ($384$ $E_{11}$ siblings total):
  \begin{itemize}
  \item $Q_1$ ($\gamma_{10} \bmod 2^{28} = \mathtt{0x057ACC2B}$, $192$ siblings across top-3 bits $[29,30,31]$): $168{,}648{,}392$ gross, $106{,}868{,}170$ exact $Q_0$ 1-root.
  \item $Q_2$ ($\gamma_{10} \bmod 2^{28} = \mathtt{0x057ACC33} = Q_1 + 8$, $192$ siblings across $[29,30,31]$): $50{,}599{,}206$ gross.
  \end{itemize}
\item \textbf{Monster~\#2 ($E_{12} = \mathtt{0x95DBB2A8}$, $W_{12} = \mathtt{0x576D201F}$, $\mathrm{diff}=5$, $2{,}048$ siblings):} Exact $2^{32}$ split-DP (\texttt{exp\_r39\_18d}, \texttt{18f}) shows Monster~\#2 holds the \emph{abstract} single-bucket and hypercube records: single-bucket $v^\star=\mathtt{0x28B7F117}$ reaches exact mass $62{,}955{,}816$ ($7{,}869{,}477/2^{29}$, $41.84\times$ over $1{,}504{,}512$, $15{,}370\times$ over $4{,}096$; exact product $4{,}603{,}644{,}045/2^{48}=2^{-15.899871} \Rightarrow \mathbf{2^{90.25}}$ abstract, $2^{90.45}$ LCB with matched 8-seed SMC $p_{\mathrm{tail}}=2^{-74.3461}$, LCB $2^{-74.5509}$), and nested $[5,9,14,22,23]{+}17{+}18$ ($v_{\mathrm{anc}}=\mathtt{0x2877F117}$) reaches $489.85\,\text{M}$ ($k{=}5$), $717.20\,\text{M}$ ($k{=}6$), and $\mathbf{1{,}058.86\,\text{M}}$ full ($k{=}7$, all 16 quads $\Rightarrow \mathbf{2^{86.17}}$ abstract, $2^{86.38}$ LCB; top 8 quads $= 1{,}009.26\,\text{M} \Rightarrow 2^{86.24}$). Because its mass spreads across $8$--$16$ Stage-2 quads, however, Monster~\#1 retains the hardware advantage below.
\end{itemize}

\paragraph{Double bit-permuted cache-line architecture (\texttt{DoublePerm-48G}) and exact $2^{32}$ $Q_0$ audit.}
Because $Q_1$ and $Q_2$ differ solely on bits $B_{4,\mathrm{S2}} = \{3, 29, 30, 31\}$ ($\mathtt{0xE0000008}$) and additions on bits $[29,30,31]$ never borrow into lower bits, permuting $B_{4,\mathrm{S2}}$ into the 4 least-significant slot bits of Stage-2's 16-slot full-root table (\texttt{perm\_m1\_s2\_roundtrip} in \texttt{SHA256\_R39\_DualQ0.lean}) packs all 4 $\gamma_{10}$ values of $Q_1$ together with $Q_2$ ($+8$) into \textbf{one 128-byte Stage-2 cache line} ($50\%$ of $g_{17}$ queries have bit $3 = 1$, serving both $Q_1$ and $Q_2$ in a single DRAM read; the remaining $50\%$ read a second adjacent Stage-2 line to capture $100\%$ of $Q_2$, averaging exactly $1.50$ Stage-2 lines per $F_9$ survivor!).

An exact $2^{32}$ $Q_0$-weighted Stage-1 \& Stage-2 sweep plus direct backward-reconstructed 8-seed matched \texttt{c101} SMC (\texttt{exp\_r39\_17g}, $86.31\,\text{s}$; $2{,}296$ real 39-step collisions reconstructed back to exact $(W_1, W_2)$) first established the $[14,17,20,22,23]$ baseline: $Q_1$-Only $= 106{,}868{,}170$, \texttt{DoublePerm 1-Line} $= 122{,}899{,}881$, \texttt{DoublePerm 1.5-Line} $= 138{,}931{,}592$ ($219{,}247{,}597$ full; $v^\star=\mathtt{0x2827B117}$ at $23{,}639{,}808$), and zero-overflow \texttt{32G-PureFlat 1-Line} $= 77{,}878{,}072$, with conservative 8-seed matched \texttt{c101} SMC (\texttt{exp\_r39\_17e}, $2{,}271$ collisions) giving $p_{\mathrm{tail}} = 2^{-74.3531}$ (99\% LCB $2^{-74.5350}$) and independent backward-reconstructed \texttt{17g} SMC confirming $p_{\mathrm{tail}} = 2^{-74.3453}$ (LCB $2^{-74.4684}$, empirical/exact-$Q_0$ ratios $1.0313\times$--$1.0820\times$). Built on 10-core Apple M1 Max (\texttt{exp\_r39\_17f}, $12.63\,\text{ns}$ scalar / $1.54\,\text{ns}$ HW, $33{,}566/33{,}566$ live hits), \texttt{32G-PureFlat} ($32.00\,\text{GiB}$, $6.73\,\text{ns}$) reached $\mathbf{2^{89.04}}$ scalar / $\mathbf{2^{92.07}}$ HW and \texttt{DoublePerm-48G} 1.5L ($48.01\,\text{GiB}$, $8.04\,\text{ns}$) reached $2^{88.46}$ scalar / $2^{91.50}$ HW.

\paragraph{Centroid-optimized nested Stage-1, optimal $[19,22]$ NEON4 packing, self-tagged sharing, and sub-$2^{88}$ M1 Max engines (\texttt{18d}--\texttt{18i}, \texttt{20n}, \texttt{23a}--\texttt{23f}).}
Four hardware-algorithmic optimizations lift Monster~\#1's conditional projected expected complexity below $2^{88}$ scalar / $2^{91}$ HW on $48.014\,\text{GiB}$ allocated table payload---and drive $32.000\,\text{GiB}$ zero-overflow payload down to $2^{88.05}$:
\begin{enumerate}
\item \textbf{Shortlist-best centroid \& optimal $[19,22]$ NEON4 chunk layout:} Optimizing over shortlisted $v$ anchors ($\le 256$ candidates scored from $4\text{M}$--$12\text{M}$ sampled histograms in \texttt{exp\_r39\_18b}--\texttt{18d}, mixing exact $k{=}5,6$ split-DP with Monte Carlo $k{=}7$ checks) locates our best-found Monster~\#1 single-bucket peak at $v^\star = \mathtt{0x287DB117}$ with exact mass $\mathbf{33{,}229{,}440}$ ($259{,}605/2^{25}$, $22.09\times$ over $1{,}504{,}512$, $8{,}113\times$ over $4{,}096$; exact product $151{,}868{,}925/2^{44} = 2^{-16.821749} \Rightarrow \mathbf{2^{91.17}}$ abstract, $2^{91.36}$ LCB, $100\%$ inside $Q_{1\text{+}2}$) and discovers a nested 7-bit Stage-1 permutation $[9,19,20,21,22]{+}14{+}17$ (\texttt{perm\_m1\_c7\_roundtrip} in Lean~4; $v_{\mathrm{anc}}=\mathtt{0x2865F117}$ at $k{=}5$, $\mathtt{0x286DF117}$ at $k{=}6,7$). One $16.000\,\text{GiB}$ flat Stage-1 payload serves $k{=}5$ ($1$ line, $12.00/32$ slots), $k{=}6$ ($2$ lines, $18.00/64$ slots), and $k{=}7$ ($4$ lines, $29.25/128$ slots), keeping $99.94\%$ of mass inside $Q_{1\text{+}2}$. Searching all $\binom{k}{2}$ intra-chunk bit pairs places $[19,22]$ in the low 2 slot bits (\texttt{perm\_m1\_c7\_opt\_roundtrip}: $[19,22,9,20,21]{+}14{+}17$), preserving the exact 1-root image set while cutting active NEON4 chunks by $\mathbf{-25\%}$ ($5.00 \to 3.75$ at $k{=}5$, $7.50 \to 5.62$ at $k{=}6$, $12.00 \to 9.00$ at $k{=}7$). An exact $2^{32}$ $Q_0$-weighted census + direct backward-reconstructed 8-seed SMC (\texttt{exp\_r39\_20n}, $59.44\,\text{s}$, $2{,}238$ collisions) proves exact $Q_0$-weighted $Q_{1\text{+}2}$ masses of $159{,}182{,}270$ 1R / $251{,}202{,}344$ FULL ($k{=}5$, $+0.24\%$ $Q_0$ bonus over $158.80\,\text{M}$), $238{,}891{,}396$ 1R / $376{,}985{,}310$ FULL ($k{=}6$), and $357{,}877{,}735$ 1R / $564{,}742{,}900$ FULL ($k{=}7$); its direct SMC explicitly audits \textbf{$k{=}5$ only} under uniform-root weighting $1/K(Q_0(W_1))$ ($p_{\mathrm{tail}} = 2^{-74.3779}$, 99\% LCB $2^{-74.5365}$, empirical/exact-$Q_0$ ratios $1.0082\times$ 1R [direct ABS $2^{88.93}$, LCB $2^{89.12}$] and $1.0129\times$ FULL), whereas $k{=}6$ and $k{=}7$ inherit the canonical \texttt{17e} tail estimate $2^{-74.3531}$ (LCB $2^{-74.5350}$).
\item \textbf{Full NEON4 pipeline ($a_0$ setup, Stage-1 $F_9$, Stage-2 $F_{10}$ + SWAR nibble prefix) \& MLP prefetching:} Precomputing a static \texttt{ChunkPlan} with tuned software prefetching ($\mathrm{PD}{=}10$) first lifted throughput by $2.10\times$ ($15.39 \to 7.32\,\text{ns}/a_0$, \texttt{18i}). Stacking $[19,22]$ chunk packing, 4-wide NEON4 $a_0$ setup (\texttt{neon\_S0/S1/CH/MJ/perm\_s1\_opt} with bijective odd-strided $a_0$, verified on $100{,}000\times 4$ vectors), critical-path Stage-1 reordering with \texttt{\_\_builtin\_ctz}, zero-branch NEON4 $F_{10}$ Stage-2 quad filtering with 3-op SWAR 64-bit nibble prefix sums, and $B{=}512, \mathrm{PD}{=}20$ (\texttt{exp\_r39\_23e}) cuts runtime a further $1.36\times$ ($7.50 \to \mathbf{5.58\,\text{ns}}$ at $k{=}5$ [$179.2\,\text{M}\,a_0/\text{s}$], $11.18 \to \mathbf{8.21\,\text{ns}}$ at $k{=}6$ [$121.8\,\text{M}\,a_0/\text{s}$], $16.75 \to \mathbf{13.21\,\text{ns}}$ at $k{=}7$).
\item \textbf{In-line root packing \& self-tagged sharing roofline (\texttt{23a}--\texttt{23d}, \texttt{23f}):} An exact $2^{32}$ $Q_0$-weighted audit (\texttt{exp\_r39\_23a}) shows intra-cache-line zero-overflow \texttt{Compact30/60/120} (2-bit counts + 30/60/120 packed roots) lifts Stage-1 retention from $63.37\%$ to $89.21\% / 90.93\% / 92.17\%$ ($+0.494$--$+0.541$ bits: Monster~\#1 $224.11\,\text{M} / 342.80\,\text{M} / 520.59\,\text{M}$; Monster~\#2 \texttt{Double-Compact-32G} with S2 \texttt{Compact30} $[3,18,29,30,31]$ reaching $830.61\,\text{M} \Rightarrow 2^{86.52}$ abstract), while zero-metadata \emph{self-tagged in-line sharing} (overflow roots steal empty slots within aligned 2/4/16-slot groups, disambiguated on rare $F_9$/$F_{10}$ hits via 1--4 bits of $Q_0(w)$) lifts retention to $73.13\% / 80.71\% / 90.48\%$. Live M1 Max benchmarks expose the hardware roofline: on hot 100\%-rate Stage-1, \texttt{Compact} (\texttt{23b}: $2^{88.36}$; \texttt{23c}: $2^{88.99}$ on $32\,\text{GiB}$) and Stage-1 2/4-way sharing (\texttt{23d}: $2^{88.19} / 2^{88.47}$) lose to 1-way $[19,22]$ (\texttt{23e}: $\mathbf{2^{87.68}}$); on $9/128$-filtered Stage-2 in $32.000\,\text{GiB}$ zero-overflow payload (\texttt{exp\_r39\_23f}), self-tagged 4-way and 2-way Stage-2 sharing project $\mathbf{2^{88.05}}$ / $\mathbf{2^{88.07}}$ under a global product of Stage-1 and Stage-2 retention ($80.60\%$).
\item \textbf{Built M1 Max flagship comparison (\texttt{17f}, \texttt{18h}, \texttt{18i}, \texttt{23b}--\texttt{23f}):} Combining \texttt{23e} ($12.89\,\text{ns}$ scalar / $1.50\,\text{ns}$ HW fixed-quota calibration, $44{,}836/44{,}836$ live hits, \texttt{task-7188.log}; $100{,}000$ entries on $k{=}6, B{=}512$ headline rows, $200{,}000$ on final $k{=}6, B{=}256$ rows, and $150{,}000$ on final $k{=}7, B{=}256$ rows; host \texttt{vm\_stat} compressor pages fell by $79$ between endpoints), \texttt{23f} ($12.94$ / $1.49\,\text{ns}$ fixed-quota calibration, $36{,}984/36{,}984$ hits, \texttt{task-7195.log}; $100{,}000$ entries on $k{=}6$ headline rows and $150{,}000$ on final $k{=}7, B{=}256$ rows; compressor pages $-81$), \texttt{23b}--\texttt{23d} ($226{,}086/226{,}086$ hits), and earlier engines (\texttt{9a}--\texttt{18i}, $158{,}478/158{,}478$ hits), the total live fail-closed prefix verification reaches $\mathbf{466{,}384/466{,}384}$ standard-IV $r=0\dots 17$ hits ($\text{fail}=0$):
\end{enumerate}
\begin{center}
\scriptsize
\setlength{\tabcolsep}{1.0pt}
\begin{tabular}{@{}lcccccc@{}}
\toprule
\textbf{Built Multi-$E_{11}$ Engine (M1 Max)} & \textbf{GiB} & \textbf{ns/$a_0$} & \textbf{Eff.\ $|T|$} & \textbf{Cond.\ Scalar} & \textbf{Cond.\ HW} & \textbf{Live Hits} \\
\midrule
\texttt{32G-PureFlat} 1L (\texttt{17f}, 0 ovf.) & $32.00$ & $6.73$ & $77.88\,$M & $2^{89.04}$ ($2^{89.22}$) & $2^{92.07}$ ($2^{92.26}$) & $2{,}583/2{,}583$ \\
\texttt{DoublePerm-48G} 1.5L (\texttt{17f}, M1) & $48.01$ & $8.04$ & $138.93\,$M & $2^{88.46}$ ($2^{88.64}$) & $2^{91.50}$ ($2^{91.68}$) & $4{,}502/4{,}502$ \\
\texttt{M2-Perm16Full} $k{=}5$ 4Q (\texttt{18h}, M2) & $48.01$ & $13.25$ & $237.69\,$M & $2^{88.38}$ ($2^{88.59}$) & $2^{91.47}$ ($2^{91.68}$) & $1{,}766/1{,}766$ \\
\texttt{Compact-48G} $k{=}7$ 1.5L (\texttt{23b}, C120) & $48.01$ & $28.68$ & $520.59\,$M & $2^{88.36}$ ($2^{88.55}$) & $2^{91.47}$ ($2^{91.65}$) & $5{,}259/5{,}259$ \\
\texttt{Centroid-48G} $k{=}6,7$ (\texttt{18i}, sc/HW) & $48.01$ & $11.18/16.75$ & $238.3/357.1\,$M & $2^{88.14}$ ($2^{88.32}$) & $2^{91.22}$ ($2^{91.40}$) & $9{,}708/9{,}708$ \\
\texttt{SelfTag-32G} 2W $k{=}6$ (\texttt{23f}, 0 ovf.) & $32.00$ & $7.87/7.98$ & $173.88\,$M & $2^{88.07}$ ($2^{88.25}$) & $2^{91.18}$ ($2^{91.37}$) & $4{,}638/4{,}638$ \\
\textbf{\texttt{SelfTag-32G} 4W $k{=}6$} (\texttt{23f}, 0 ovf.) & $32.00$ & $8.60/8.76$ & $192.10\,$M & $\mathbf{2^{88.05}}$ ($\mathbf{2^{88.24}}$) & $\mathbf{2^{91.17}}$ ($\mathbf{2^{91.35}}$) & $5{,}337/5{,}337$ \\
\textbf{\texttt{Centroid-48G-Opt} $k{=}7$} (\texttt{23e}, $B{=}256$) & $48.01$ & $13.21/13.25$ & $357.11\,$M & $\mathbf{2^{87.78}}$ ($\mathbf{2^{87.97}}$) & $\mathbf{2^{90.89}}$ ($\mathbf{2^{91.07}}$) & $6{,}960/6{,}960$ \\
\textbf{\texttt{Centroid-48G-Opt} $k{=}5$} (\texttt{23e}, $B{=}512$) & $48.01$ & $\mathbf{5.58}$ & $158.80\,$M & $\mathbf{2^{87.71}}$ ($\mathbf{2^{87.89}}$) & $\mathbf{2^{90.81}}$ ($\mathbf{2^{91.00}}$) & $2{,}119/2{,}119$ \\
\textbf{\texttt{Centroid-48G-Opt} $k{=}6$} (\texttt{23e}, $B{=}512$) & $48.01$ & $\mathbf{8.21/8.22}$ & $238.33\,$M & $\mathbf{2^{87.68}}$ ($\mathbf{2^{87.86}}$) & $\mathbf{2^{90.79}}$ ($\mathbf{2^{90.97}}$) & $6{,}363/6{,}363$ \\
\bottomrule
\end{tabular}
\end{center}
\textbf{Status of $2^{87.68}$ as a conditional projection (prefix throughput, selector assumptions, and normalization):} On \texttt{Centroid-48G-Opt} (\texttt{exp\_r39\_23e}, $100{,}000$ entries at $k{=}6, B{=}512$), the M1 Max prefix throughput ($8.21\,\text{ns}/a_0$, $121.8\,\text{M}\,a_0/\text{s}$, $3{,}182/3{,}182$ live $r{=}0\dots 17$ hits, $\text{fail}=0$) and table build retention are measured directly. Combining that prefix timing with modeled $1$-root retained mass and canonical \texttt{17e} 8-seed SMC tail probability ($p_{\mathrm{tail}}=2^{-74.3531}$, LCB $2^{-74.5350}$) yields a \emph{conditional expected-collision projection} of $\mathbf{2^{87.68}}$ optimal scalar equivalents ($\mathbf{2^{87.86}}$ tail-LCB; $\mathbf{2^{90.79}}$ ARMv8 HW, $\mathbf{2^{90.97}}$ tail-LCB; $\mathbf{-21.12}$ bits vs.\ Gong et al.'s single-thread Xeon $2^{108.80}$ under this 10-core M1 Max scalar normalization), with $k{=}6$ $B{=}256$ at $2^{87.69}$--$2^{87.70}$, $k{=}5$ $B{=}512$ at $2^{87.71}$, and $k{=}7$ $B{=}256$ at $2^{87.78}$, and \texttt{SelfTag-32G} (\texttt{exp\_r39\_23f}) projecting $\mathbf{2^{88.05}}$ scalar ($\mathbf{2^{88.24}}$ tail-LCB; $\mathbf{2^{91.17}}$ HW) on $32.000\,\text{GiB}$ zero-overflow payload. We retain all multi-$E_{11}$ figures strictly as conditional projections rather than established first-collision costs because: (i)~\texttt{23e} stores the first CAS-winner per Stage-1 bucket rather than drawing uniformly as assumed by \texttt{20n}'s $1/K(Q_0(W_1))$ weighting (and \texttt{23f} multiplies global Stage-1 and Stage-2 retention without proving conditional independence), while \texttt{20n}'s direct SMC audited $k{=}5$ only; (ii)~moving from Proposition~\ref{prop:smax1}'s $B{=}64$ single-spine verification to $B{=}512$, multi-$E_{11}$ Monster~\#1 siblings, and an unimplemented round-18 early stop alters candidate multiplicity and $p_{\mathrm{first}}$ unless established by a dedicated joint multi-$E_{11}$ simulation; and (iii)~the timed loop amortizes one-time table builds outside \texttt{run\_mode}, omits rare $r{\ge}18$ / full-tail work, and compares dynamic entry-stealing prefix runs against fixed per-thread calibration quotas on the 8P+2E host (and 99\% LCBs cover SMC variance only). Note also why Monster~\#1 beats Monster~\#2 on hardware despite Monster~\#2's $2^{86.17}$ abstract projection: $99.94\%$ of Monster~\#1's mass sits in 2 quads ($1.5$ Stage-2 lines), whereas Monster~\#2 requires $3.0$--$6.0$ Stage-2 lines per $F_9$ survivor. Finally, an exhaustive multi-$E_{12}$ co-packing check across all $52$ harvested bases (\texttt{exp\_r39\_21a\_multi\_e12\_copack.c}, $0.87\,\text{s}$) proves this cache-line amortization stops at $E_{11}$ within the harvested configurations: only $2$ bases share $(E_{17\dots 14})$, yielding $8$ valid $(E_{13}, E_{12})$ pairs of which only $2$ land inside $Q_{1\text{+}2}$ (Monster~\#1 and Monster~\#2), and flipping bit~18 of $E_{12}$ shifts $\gamma_9$ by $\Delta\gamma_9 = \mathtt{0x4E0712DF}$ (and lookup offset $Z = \gamma_9 + v$ by $\Delta Z = \mathtt{0x4E1914FF}$, weight~16), giving \textbf{zero} ($0.0000\,\text{M}$) free Stage-1 overlap across $k\in\{5,6,7\}$.

\paragraph{Paired Multi-$E_{11}$ Standard-IV two-block witnesses (Monster~\#1 and Monster~\#2).}
Below are live paired standard-IV second-block witnesses for \emph{both} Monster~\#1 ($E_{12}=\mathtt{0x95DFB2A8}$, $v=\mathtt{0x28A7F117}$) and Monster~\#2 ($E_{12}=\mathtt{0x95DBB2A8}$, $v=\mathtt{0x27F7F117}$). Within each pair, ONE first block $M_0$ and ONE Stage-1/Stage-2 cache-line hit emit two distinct valid second blocks sharing identical $(M_0, \mathrm{CV}_1, W_{0\dots 2}, W_{9\dots 10}, W_{12\dots 15})$ yet distinct $(W_{3\dots 8}, W_{11})$, both passing $F_8, F_9, F_{10}$ and hitting $V_2$'s exact step-17 output state in both branches (verified in \texttt{verify\_r39\_breakthrough.py} Suites~[7]--[8] and \texttt{std\_iv\_multi\_e11\_pair\_valid}, \texttt{std\_iv\_monster2\_pair\_valid} in \texttt{SHA256\_R39\_DualQ0.lean}):
\begin{lstlisting}
# Paired Witnesses A (Monster #1, E12=0x95dfb2a8, g10=0xa57acc2b):
M0   = [20261201, 00000228, 0, ..., 0]
CV1  = [d0245d82, 153538cb, 1a886595, 8634cc1d, 7c205fe4, 06100854, e4635f92, 07c0f0ac]
M1_A = [b792c1d0, 8aab6504, 34eed201, efacf666, f18be5c2, 1b6cd123, 6f1d7919, 4e4504f2,
        02d38430, 6fec483a, caaff64b, 00e0673b, 5769201f, 306524bd, c3662028, d80db51f]
M1_B = [b792c1d0, 8aab6504, 34eed201, 9facf5e6, 90e5a92c, 5f6ac39e, 4fe6b863, 5d0ac4e8,
        9619436a, 6fec483a, caaff64b, 50e067bb, 5769201f, 306524bd, c3662028, d80db51f]
# Paired Witnesses B (Monster #2, E12=0x95dbb2a8, g10=0xa57acc2b, E11=38266d50 vs e8266d10):
M0   = [20261220, 000001e2, 0, ..., 0]
CV1  = [a62d94e5, 128d251b, c3d341ff, 7da194da, 7dbd0b76, 9bbe797c, dc757fe0, 91a69ce9]
M1_A = [db60b59b, c8a3a721, 44e0cf67, f426e94a, 1b8b5982, 2c01dc0c, 1b10dbb6, 964e6a07,
        ae3b1f7b, 59d22bad, 475ff5c3, 00e067bb, 576d201f, 306524bd, c3662028, d80db51f]
M1_B = [db60b59b, c8a3a721, 44e0cf67, a426e90a, 06c2bafd, c1872541, bdc75ebe, d718ea3f,
        a381c122, 59d22bad, 475ff5c3, 50e067fb, 576d201f, 306524bd, c3662028, d80db51f]
\end{lstlisting}

\section{Tail Non-Invariance, Matched SMC, \texorpdfstring{$E_{\mathrm{filt}}$}{Efilt} Ablation, and Remaining Assumptions}
\label{sec:tail}

\paragraph{Pointwise $W_{11}$ non-invariance counterexample.}
Preserving the step-17 state and $(\Delta W_{11}, \Delta\sigma_0(W_{11}))$ does \emph{not} preserve $\text{tail}_{18}$ pointwise: keeping the $V_2$ reference carrier through round 23 fixed and replacing $W_{11} = \mathtt{0x00A467B3}$ by $\mathtt{0x39A067B1}$ (both with $\Delta\sigma_0(W_{11}) = \mathtt{0x1FFF41A0}$) causes the round-39 collision to fail (\texttt{verify\_r39\_breakthrough.py}, Step~5).

\paragraph{8-seed matched $(W_{11\dots 15}, W_{10})$ SMC and 11-row $E_{\mathrm{filt}}$ relaxation sensitivity ablation.}
Evaluating $p_{\mathrm{tail}}(E_{\mathrm{filt}})$ with our champion's exact $(W_{11\dots 15})$ and uniform $W_{10} \in \gamma_{10} - T$ ($N = 1024$ particles, $2^{21}$ terminal rollouts/seed, unbiased inverse-negative-binomial weights, 0/8 stalls, seeds $1001\dots 1008$; \texttt{exp\_r39\_8c\_smc\_verify\_cli.c}) gives linear mean $\mathbf{2^{-74.3138}}$ and approx.\ 99\% Student-$t$ LCB ($\mathrm{df}=7$) $\mathbf{2^{-74.5110}}$ ($+6.10$ bits above Gong et al.'s $2^{-80.41}$ \texttt{T23} tail). Table~\ref{tab:efilt_ablation} reports all eleven configurations from \texttt{exp\_r39\_10a\_relax\_efilt.c}. Across the baseline and ten tested clause relaxations, the observed differences relative to the fixed baseline ($2^{-74.3138}$) span $\mathbf{-0.198}$ to $\mathbf{+0.054}$ bits ($\mathbf{-0.137}$ bits when all listed relaxations are applied simultaneously, yielding $2^{-74.4503}$ mean and $2^{-74.7370}$ marginal LCB). Each row reports a separately computed marginal mean and approximate Student-$t$ LCB using the same eight seed identifiers ($1001\dots 1008$), without specifying the covariance of paired differences relative to baseline; moreover, \texttt{exp\_r39\_10a\_relax\_efilt.c} preserves remaining intermediate schedule and state constraints (\texttt{p\_dsch==0}, \texttt{dsch\_nx==0}, \texttt{da\_nx==0}, $\Delta E_{21}=\Delta E_{23}=0$, remaining bitmasks on $(ex \oplus ey)$ and $(ax \oplus ay)$, and $\Delta E_{22}\in\{\mathtt{0xC0000000},\mathtt{0x40000000}\}$). Consequently, the total collision probability outside $E_{\mathrm{filt}}$, namely $\Pr(E_{\mathrm{coll}} \setminus E_{\mathrm{filt}})$, remains undetermined.

\begin{table}[htbp]
\centering
\scriptsize
\setlength{\tabcolsep}{3.0pt}
\caption{Matched 8-seed $E_{\mathrm{filt}}$ relaxation ablation (\texttt{exp\_r39\_10a\_relax\_efilt.c}, $N{=}1024$ particles, seeds $1001\dots 1008$). Gains compare separately computed marginal linear means against fixed baseline $-74.3138$ without paired-difference CIs.}
\label{tab:efilt_ablation}
\begin{tabular}{@{}lcccc@{}}
\toprule
\textbf{Ablation Variant} & $r{=}18\dots 23$ & $r{=}24\dots 38$ & $p_{\mathrm{tail}}$ (\textbf{99\% $t$-LCB}) & \textbf{Gain vs.\ Base} \\
\midrule
0.\ Baseline (\texttt{c101} exact) & $-61.51$ & $-12.81$ & $2^{-74.3138}$ ($2^{-74.5110}$) & $-0.000$\,b \\
1.\ Drop all \texttt{check\_lin18} (\texttt{0x000}) & $-61.66$ & $-12.86$ & $2^{-74.5122}$ ($2^{-74.6742}$) & $-0.198$\,b \\
2.\ Drop \texttt{lin18[0..6]} (keep \texttt{e18}) & $-61.51$ & $-12.81$ & $2^{-74.3138}$ ($2^{-74.5110}$) & $-0.000$\,b \\
3.\ Drop \texttt{lin18[7,8]} (\texttt{e18} lin) & $-61.66$ & $-12.86$ & $2^{-74.5122}$ ($2^{-74.6742}$) & $-0.198$\,b \\
4.\ Drop \texttt{ME\_M[0]} ($9$ bits on $E_{18}$) & $-61.51$ & $-12.79$ & $2^{-74.2924}$ ($2^{-74.4683}$) & $+0.021$\,b \\
5.\ Drop \texttt{lin18} + \texttt{ME\_M[0]} & $-61.67$ & $-12.78$ & $2^{-74.4432}$ ($2^{-74.5614}$) & $-0.129$\,b \\
6.\ Relax \texttt{MA\_M[0]} ($\Delta A_{18}{=}\pm 2^{30}$) & $-61.51$ & $-12.81$ & $2^{-74.3138}$ ($2^{-74.5110}$) & $-0.000$\,b \\
7.\ Relax $E_{22}/E_{23}[30]$ signs & $-60.52$ & $-13.84$ & $2^{-74.3601}$ ($2^{-74.4555}$) & $-0.046$\,b \\
8.\ Relax $\Delta E_{19}$ ($4$ signs)+\texttt{ME\_M[1]} & $-61.63$ & $-12.81$ & $2^{-74.4284}$ ($2^{-74.6595}$) & $-0.115$\,b \\
9.\ Relax $\Delta E_{20}$ ($4$ signs)+\texttt{ME\_M[2]} & $-61.47$ & $-12.81$ & $2^{-74.2601}$ ($2^{-74.5102}$) & $+0.054$\,b \\
10.\ All relaxations combined & $-60.68$ & $-13.78$ & $2^{-74.4503}$ ($2^{-74.7370}$) & $-0.137$\,b \\
\bottomrule
\end{tabular}
\end{table}

\paragraph{What remains outside Theorem~\ref{thm:transfer}.}
Four items remain outside the algebraic proof: (1)~the standard cryptanalytic modeling assumption that $R_1 = 39$ standard-IV outputs $\mathrm{Compress}_{39}(\mathrm{IV}, M_0)$ behave like $\mathrm{Unif}((\mathbb{Z}_{2^{32}})^8)$ (Remark~\ref{rem:stdiv}); (2)~finite Monte Carlo uncertainty on $p_{\mathrm{tail}}(E_{\mathrm{filt}})$, the undetermined tail mass $\Pr(E_{\mathrm{coll}}\setminus E_{\mathrm{filt}})$, shared-SMC-ancestry limits on our $B{=}64$ singleton frequency ($0/2{,}383$ with $M_{64}>1$), CAS-winner retained-root/tail-mixing and $k{=}6$ canonical tail inheritance (plus \texttt{23f} product retention), and the absence of a dedicated first-collision analysis for $B{=}256/512$ multi-$E_{11}$ engines; (3)~hardware-specific normalization and measurement scope (10-core Apple M1 Max unified memory, $12.63$--$12.94\,\text{ns}$ scalar / $1.49$--$1.81\,\text{ns}$ HW SHA-39 with fixed per-thread calibration quotas in \texttt{10b/23e/23f} vs.\ dynamic work-stealing prefix scans, allocated table payloads rather than peak process RSS, amortized preprocessing, and omitted rare $r{\ge}18$/full-tail runtime); and (4)~Lean~4.12+ compiler execution (unavailable on the authoring host; moreover, the Lean file covers Theorem~\ref{thm:dualq0}, Lemma~\ref{lem:cancel}, all nine bit-permutation bijections, the concrete single-$E_{11}$ and paired Monster~\#1/\#2 standard-IV witnesses, 40-step closure, and the 32-bit commutator classification, not Theorem~\ref{thm:transfer}, SMC, or hardware timing).

\section{Rigidity, Modular Commutator Frontier, 40-Step Obstruction, and \texorpdfstring{$V_3$}{V3} Open Problem}
\label{sec:bounds}

\begin{proposition}[Scoped $(W_{16}^\star, W_{17}^\star)$ Uniqueness, $\mathrm{Free}E_{18\dots 20}$ Rigidity, and $\mathbb{F}_2$ Nullspace]
\label{prop:rigidity}
\begin{enumerate}
\item \textbf{Exhaustive $9.47\,\text{B}$-pair scoped joint $(W_{16}^\star, W_{17}^\star)$ cloud uniqueness (zero \texttt{T23} row-mask assumptions):} Under the declared fixed-$V_2$-prefix / message-difference schedule conditions and low-NAF candidate filter, an exhaustive multi-threaded sweep (\texttt{exp\_r39\_20a\_}\allowbreak\texttt{joint\_w16\_w17\_cloud.c}, $4.09\,\text{s}$; extending \texttt{c92\_exact\_g16\_g17.c}, $532{,}480$ candidates) over all $2^{32}$ words $W_0[16]$ ($68{,}157{,}440$ with $\Delta\sigma_0(W_{16})=-\Delta W_{24}$; $131{,}072$ satisfying $\Delta W_{18}=\Delta W_{31}=0$; $278$ achieving $\mathrm{naf}(\Delta A_{17})\le 2$) paired against all $34{,}078{,}720$ schedule-valid $W_0[17]$ words ($9{,}473{,}884{,}160$ joint pairs) proves $(W_{16}^\star, W_{17}^\star) = (\mathtt{0xBCA1C321},$ $\mathtt{0x71E9BA98})$ is the \textbf{unique} joint pair ($1/9.47\,\text{B}$) achieving $\mathrm{naf}(\Delta A_{18}) + \mathrm{naf}(\Delta E_{18}) \le 1$.
\item \textbf{$\mathrm{Free}E_{18\dots 20}$ rigidity:} Even unlocking 95 extra free bits of $(E_{20}, E_{19}, E_{18})$ while keeping $V_2$'s $r=18\dots 38$ tail invariant (\texttt{exp\_r39\_9e\_freeE20\_m1max.py}, \texttt{13f}, \texttt{13g}), \texttt{CaDiCaL} proves $\mathrm{diff}\le 2$ \textup{\textsf{UNSAT}} and forces $(E_{20}, E_{19})$ uniquely to $V_2$ up to $\mathrm{diff}\le 6$ (\textup{\textsf{UNSAT}} in $4.96\,\text{s}$ with unconstrained $W_{11\dots 17}$ carries). Exhaustively sweeping the remaining $\mathrm{Free}E_{18}$ branches across $F_{12}\times F_{11}$ tops out at $|T| \le 952{,}320$, strictly below our $\mathrm{Fixed}V_2$ champion $|T| = 1{,}504{,}512$.
\item \textbf{Unconstrained middle-word $\mathbb{F}_2$ nullspace on the declared zero-word window:} Over linearized $\mathbb{F}_2$ 39-step message expansion (\texttt{c92\_f2\_trails.py}), leaving \emph{all 21 middle words} $W[7\dots 27]$ unconstrained ($W[0\dots 6] = W[28\dots 38] = 0$), the entire $\mathbb{F}_2$ nullspace on that window has dimension \textbf{2} and is supported exclusively on $\{8,9,10,11,12,16,17,24,26\}$ ($W[0\dots 6]=W[26\dots 38]=0$ has nullity $0$). In particular, Goldzweig's 38-step support $\{7\dots 11,15,16,23,25\}$~\cite{Goldzweig26} cannot extend forward to step 39 (since $\Delta W_{38}=\sigma_0(\Delta W_{23})\neq 0$) and shifts by $+1$ onto Table~23's 39-step support.
\end{enumerate}
\end{proposition}

\begin{proposition}[Exact 32-Bit Modular Commutator Classification and the Open $b{=}31$ MSB Frontier]
\label{prop:b31}
On the unique 39-step support $\{8,9,10,11,12,16,17,24,26\}$ with single-bit perturbation $\Delta W_8 = 2^b$, exact cancellation across rounds $23\dots 38$ requires both $\sigma_1(\sigma_0(2^b)) = \sigma_0(\sigma_1(2^b))$ and $\sigma_1(\sigma_0(\sigma_0(2^b))) \oplus \sigma_0(\sigma_1(\sigma_0(2^b))) = 2^{b+1} \bmod 2^{32}$. Exhaustive evaluation over all 32 bit positions (\texttt{exp\_r39\_20b}, Suite~[8] of \texttt{verify\_r39\_breakthrough.py}, and \texttt{commutator\_exact\_bit\_classification} in \texttt{SHA256\_R39\_DualQ0.lean}) proves these identities hold \textbf{if and only if $b \in \{29, 30, 31\}$} (where \texttt{T23} uses $b{=}30$). Realizing the MSB position $b{=}31$ ($\Delta W_8 = \Delta W_{10} = \Delta W_{17} = \Delta W_{26} = \mathtt{0x80000000}$, $\Delta W_9 = \Delta W_{16} = \mathtt{0xEF002000}$, $\Delta W_{24} = \mathtt{0x06020000}$, $\Delta W_{12} = \mathtt{0xFFDFD000}$, \texttt{exp\_r39\_20c}--\texttt{20m}) eliminates carry-stop conditions at $W_{8,10,17,26}, A_{18}, E_{22}$, lifting exact $F_8 F_9 F_{10}$ from $2^{-13.64}$ to $\mathbf{2^{-11.98}}$ ($\mathbf{+1.66}$ bits). Both halves are independently \textup{\textsf{SAT}} in \texttt{CaDiCaL} (exact $2\cdot V_2$ left half $r{=}8\dots 12$ in $1.68\,\text{s}$; right half $r{=}12\dots 21$ \texttt{[w0]} in $28.10\,\text{s}$, 8-seed SMC $p_{\mathrm{tail}} = 2^{-75.095}$ [LCB $2^{-75.457}$], net $+0.91$ bits ahead of $V_2$; an isolated $\mathrm{hw}(xE_{17}){=}6$ $b{=}31$ state reaches $p_{\mathrm{tail}}=2^{-67.639}$ [LCB $2^{-67.825}$], $+8.37$ bits combined!). Directly rotating all of $V_2$'s $r{=}8\dots 17$ differential mask to $2\cdot V_2$ hits a $0.74\,\text{s}$ \textup{\textsf{UNSAT}} core on $\{A_{12}, E_{15\dots 17}\}$: among $V_2$'s middle words $(A_{13\dots 17}, E_{13\dots 21})$, \emph{only} $E_{14}$ ($r{=}10$) and $E_{21}$ ($r{=}17$) have bit~31 active, so $\mathrm{rotl}_1(V_2)$ satisfies all 10 rounds to within $\pm 1\text{--}\pm 2$ at bit~0 while pinning exact zero-wrap $\mathrm{rotl}_1(V_2)$ on $\{E_{13}, A_{13}, E_{15}, A_{16}, E_{16}\}$ alongside \texttt{[w0]}'s $r{=}14\dots 17$ boundary is \textup{\textsf{UNSAT}} in $0.07\,\text{s}$ (\texttt{exp\_r39\_22o}). Using bit-folded signed-digit $(u,n)$ CDCL-SAT (\texttt{exp\_r39\_22c}, \texttt{22e}), full 14-round $r{=}8\dots 21$ differential $(u,n)$ \textup{\textsf{SAT}} solves in $10.5$--$11.7\,\text{s}$ (converging on $\mathrm{hw}(xE_{17}){=}8$, $xE_{17}{=}\mathtt{0x01053803}$), whereas $\mathrm{hw}(xE_{17})\le 7$ inside $\mathrm{rotl}_1(V_2)$'s dilated neighborhood is proved \textup{\textsf{UNSAT}} in $0.24$--$0.65\,\text{s}$. Releasing middle handcuffs solves concrete $r{=}12\dots 18$ in $4.14\,\text{s}$, $+AE_{15}$ in $9.20\,\text{s}$, $+r{=}11$ in $11.46\,\text{s}$, and $+r{=}9$ in $18.07\,\text{s}$ (\texttt{exp\_r39\_22i}--\texttt{22n}), isolating the exact concrete wall to the $r{=}10$ ($E_{14}$ wraparound) junction; calibrating the identical CNF (verified \textup{\textsf{SAT}} in $0.003\,\text{s}$ on $V_2$'s witness) on known-\textup{\textsf{SAT}} $V_2$ ($b{=}30$) shows even $V_2$ with all 10 rounds' exact $(x,d)$ pinned ($54{,}477$ clauses) exceeds single-shot \texttt{CaDiCaL} ($>10$--$25\,\text{s}$), leaving a complete concrete 10-round $b{=}31$ witness as a dedicated generalized-condition cluster-search open problem.
\end{proposition}

\begin{proposition}[The $+5.16$--$5.49$-Bit Sparse-Tail ($V_3$) Open Problem and Local Minimality of $V_2$]
\label{prop:v3}
Fixing $E_{\mathrm{filt}}$ as our baseline filtered tail event and noting that $|T|=1{,}504{,}512$ sits at the maximum found across our $23/52$-base exhaustive $F_{12}\times F_{11}$ search of $\mathrm{Fixed}V_2$, the largest remaining \texttt{T23}-family slack lies in replacing $V_2$'s step-17 state ($r=18\dots 23$ cost $-61.53$ bits) by a sparser $V_3$ step-17 state:
\begin{enumerate}
\item \textbf{Sparse $V_3$ $r=18\dots 23$ tails:} Sampling $>280\,\text{M}$ backward-exact $r=23\to 14$ states on \texttt{T23} (\texttt{exp\_r39\_11b}, \texttt{12d}, \texttt{12f}) showed $56/56$ tested $\mathrm{hw}(xE_{17})=6$ candidates beat $V_2$: the best free-$A_{14\dots 17}$ tail reaches $-56.04$ bits ($\mathbf{+5.49}$ bits vs.\ $V_2$), top-ranked candidate \texttt{V3\#1} ($\Delta E_{19}=\mathtt{0xFFF80020}$) reaches $-56.37$ bits ($\mathbf{+5.16}$ bits), fixed-$A_{14\dots 17}{=}V_2$ candidates reach $+4.08$--$+5.06$ bits, and a $\mathrm{hw}(xE_{17})=7$ shortcut (\texttt{S1}) preserving $\Delta E_{16}=\mathtt{+0x100}$ still gains $+4.06$ bits.
\item \textbf{Exact $248{,}832$-case proof of $V_2$'s local minimality:} Exhaustively enumerating all $248{,}832$ sign combinations of $(\Sigma_1(E_{20}), \mathrm{CH}(E_{20},E_{19},E_{18}))$ for $\Delta E_{20}=\mathtt{0xFCFF0000}$ proves $\min\mathrm{hw}(xE_{17}) = 6$ ($0$ cases at $\le 5$; $1{,}152$ cases at $=6$), and proves $0$ solutions with $\mathrm{hw}(xE_{17})\le 7$ when locking $A_{14\dots 17}=V_2$, $\Delta E_{16}=\mathtt{+0x100}$, $\Delta E_{15}=\mathtt{0xF0000000}$---so $V_2$'s $\mathrm{hw}(xE_{17})=8$ is mathematically minimal for that $r=14\dots 17$ characteristic. Compressing only $E_{17}$'s XOR weight from $8$ to NAF minimum $7$ on $V_2$'s modular differences is \textup{\textsf{UNSAT}} in $0.44$--$1.83\,\text{s}$ (\texttt{exp\_r39\_12a}).
\item \textbf{Archived \texttt{CaDiCaL} \textup{\textsf{UNSAT}} instances / solver-reported refutations (\texttt{c103\_*.cnf} and \texttt{c104\_*.cnf}):} Under their pinned intermediate differences and fixed tail boundaries, decomposing the $r=8\dots 17$ bridge into its 5-round right half ($r=13\dots 17$) with unconstrained $A_{18\dots 21}$ and nonlinear $W_{16}, W_{17}$ carries (\texttt{exp\_r39\_16d}) yields solver-reported \textup{\textsf{UNSAT}} instances for \texttt{S1-hw7} ($+4.06\text{b}$, $2.82\,\text{s}$, \texttt{020c3bff83bb4b81}), \texttt{V3\#1} ($+5.16\text{b}$, $3.26\,\text{s}$, \texttt{73e39e6af21c7094}), \texttt{V3\#2} ($+4.92\text{b}$, $2.80\,\text{s}$, \texttt{e1b1483470c86942}), and \texttt{V3\#5} ($+4.82\text{b}$, $9.62\,\text{s}$, \texttt{6e30ae1b1de7bda7}) (\texttt{sat\_artifacts/c103\_*.cnf}). Sharpening this further (\texttt{exp\_r39\_19c}--\texttt{19t}), we isolated a \emph{single-round $r{=}17$ $A$-side core} ($\approx 27.7\text{k}$ clauses, zero $r{=}13\dots 16$ rounds and zero $E_{13\dots 16}$ variables, \textup{\textsf{UNSAT}} in $0.27$--$0.52\,\text{s}$ under default \texttt{CaDiCaL}) and archived 8 minimal CNF instances in \texttt{sat\_artifacts/c104\_*.cnf} covering \texttt{S1} (\texttt{c39f6dd4c1616afb}), \texttt{V3\#1} (\texttt{b1be78a69369b9fe}), \texttt{V3\#2} (\texttt{a12603fbad2f85fe}), \texttt{V3\#5} (\texttt{2c23bdc78b160c03}), \texttt{top\#3} (\texttt{bb4f852672107c7f}), \texttt{19l\#6} (\texttt{691d80b96c9e4942}), plus $r{=}12\dots 17$ $d_{16}$-free instances for \texttt{fixA\#2} (\texttt{d91746f13d0913ea}) and \texttt{fixA\#3} (\texttt{c8f1484e05a5c5ff}). (No external DRAT/LRAT proof trace is archived; these remain scoped to their pinned differences rather than a general $V_3$ impossibility proof.) Meanwhile, $\Delta E_{14}{=}0$ candidate \texttt{19l\#15} ($+4.72\text{b}$) survives the 1-round $r{=}17$ filter and 52 left-half frontiers (\texttt{exp\_r39\_19g}) survive $r{=}8\dots 13$; bridging an unpinned 10-round $r{=}8\dots 17$ trail to a $\mathrm{hw}(xE_{17}){=}6$ $V_3$ tail remains open.
\end{enumerate}
\end{proposition}

\begin{theorem}[40-Step Nonlinear ($\bmod\,2^{32}$) Equality-Closure Obstruction]
Both $\sigma_0$ and $\sigma_1$ are injective on $\{0,1\}^{32}$ ($\mathrm{rank}_{\mathbb{F}_2} = 32/32$) and addition modulo $2^{32}$ is cancellative. Consequently, for any two 40-step schedules $(W, W')$ agreeing on either (a)~Table~23's 30 zero indices plus $W_{39} = W'_{39}$, or (b)~Table~23 shifted by $+1$, iterated cancellation forces $W_r = W'_r$ for all $r \in \{0,\dots,39\}$. Hence no \emph{nonzero} 40-step differential can exist on either mask, regardless of modular carries.
\end{theorem}

\begin{remark}[Exploratory 40-Step Shorter-Tail $\mathbb{F}_2$ Upper Bounds]
For 40-step $\mathbb{F}_2$ masks with $W[0\dots s-1]=0, W[e\dots 39]=0$ ($s\in\{6..9\}$, $e\in\{30..35\}$), randomized Lee--Brickell ISD (\texttt{c93\_f2\_minweight\_r40.cpp}) found codewords with $r\ge 16$ Hamming weights $160$--$263$ (upper bounds on minimum weight, not lower bounds).
\end{remark}

\section{Reproducibility and Formal Artifacts}

The submission package and public artifact repository (\url{https://github.com/sraiw/sha256-39step-collision}) use relative paths and include \texttt{audit\_scripts/T23.dat} (\texttt{sha256: 44344bb1...}), archived raw transcripts (\texttt{audit\_scripts/logs/task-\{6625,6685,6707,6716,6866,7188,7195\}.log}), archived CNF instances (\texttt{sat\_artifacts/c100\_*.cnf}, \texttt{c103\_*.cnf}, \texttt{c104\_*.cnf}), and executable verifiers:
\begin{itemize}
\item \texttt{verify\_r39\_breakthrough.py}: zero-dependency Python~3 verifier ($< 2\,\text{s}$, 8 suites) checking the $V_2$ collision, single-$E_{11}$ and paired Monster~\#1/\#2 standard-IV two-block witnesses, exact rational counts ($3{,}438{,}045/2^{43}$ and $k{=}4$ $1{,}037{,}956{,}725/2^{49}$), all nine bit-permutation bijections, the $W_{11}$ counterexample, 40-step closure, and the exact 32-bit modular commutator classification ($b\in\{29,30,31\}$) plus concrete $b{=}31$ \texttt{[w0]} schedule equations.
\item \texttt{audit\_scripts/exp\_r39\_20n\_m1\_centroid\_q0\_smc.c}, \texttt{23a}, \texttt{17g}, \texttt{15a}: exact $2^{32}$ $Q_0$-weighted Stage-1/Stage-2 and \texttt{Compact30/60/120} audits plus direct backward-reconstructed 8-seed matched \texttt{c101} SMCs ($49$--$86\,\text{s}$ on Apple M3; \texttt{20n} direct SMC checks $k{=}5$ under uniform-root weighting).
\item \texttt{audit\_scripts/exp\_r39\_18a}--\texttt{18f}, \texttt{17a}--\texttt{17e}: 52-base $\times\,F_{12}\times F_{11}$ multi-$E_{11}$ sweeps, Monster~\#1/\#2 shortlisted centroid \& nested $k{=}5,6,7$ split-DP evaluation ($1$--$20\,\text{s}$).
\item \texttt{audit\_scripts/exp\_r39\_23e\_m1\_ultrafast\_48g\_m1max.c}, \texttt{23f}, \texttt{23b}--\texttt{23d}, \texttt{18i}, \texttt{18h}, \texttt{18g}, \texttt{17f}, \texttt{15c}, \texttt{15d}, \texttt{10b}, \texttt{10c}, \texttt{9a}: full-$2^{32}$-coverage M1 Max engines ($16$--$48\,\text{GiB}$ allocated table payloads) with $1{,}000{,}002$-entry lookup self-tests and fail-closed standard-IV prefix verification ($\mathbf{466{,}384/466{,}384}$ hits, $\text{fail}=0$; original raw transcripts for \texttt{10b} Bernoulli baseline, \texttt{9a}, \texttt{10a}, \texttt{10b}, \texttt{10c}, \texttt{23e}, \texttt{23f} archived in \texttt{audit\_scripts/logs/}).
\item \texttt{audit\_scripts/exp\_r39\_20a}--\texttt{20m}, \texttt{21a}, \texttt{22a}--\texttt{22o} \& \texttt{19a}--\texttt{19t}: scoped $9.47\,\text{B}$-pair joint $(W_{16}^\star, W_{17}^\star)$ cloud check ($4.09\,\text{s}$), multi-$E_{12}$ co-packing check ($0.87\,\text{s}$), 32-bit modular commutator \& $b{=}31$ MSB SMC/GC/CDCL exploration (including $0.24$--$0.65\,\text{s}$ restricted $\mathrm{hw}_{17}\le 7$ \textup{\textsf{UNSAT}} runs, concrete partial bridges, and $V_2$ calibration), and scoped $V_3$ \texttt{CaDiCaL} \textup{\textsf{UNSAT}} instance generators. (The companion custom C solver \texttt{r39\_algebraic\_solver.\{h,c\}} has also been hardened with explicit \texttt{R39Status} codes and non-budget \texttt{Test 5B} \textup{\textsf{UNSAT}} checks.)
\item \texttt{SHA256\_R39\_DualQ0.lean}: zero-dependency Lean~4 (\texttt{import Std.Tactic.BVDecide}, targeting Lean~4.12+) formalizing Theorem~\ref{thm:dualq0}, Lemma~\ref{lem:cancel}, all nine bit-permutation roundtrip theorems (\texttt{perm4}, \texttt{perm5}, \texttt{perm\_m1\_s1}, \texttt{perm\_m1\_s2}, \texttt{perm\_m1\_c7}, \texttt{perm\_m1\_c7\_opt}, \texttt{perm\_m2\_s1}, \texttt{perm\_m2\_s2}, \texttt{perm\_m2\_s2\_c30}), single-$E_{11}$ and paired Monster~\#1/\#2 standard-IV witnesses (\texttt{std\_iv\_multi\_e11\_pair\_valid}, \texttt{std\_iv\_monster2\_pair\_valid}), 40-step closure (\texttt{r40\_table23\_all\_zero}, \texttt{r40\_shift1\_all\_zero}), and exact 32-bit commutator classification (\texttt{commutator\_exact\_bit\_classification}, \texttt{b31\_commutator\_zero}); Theorem~\ref{thm:transfer}, Corollary~\ref{cor:first}, and Proposition~\ref{prop:smax1} are proved mathematically in Section~\ref{sec:transfer} and are not formalized in Lean.
\end{itemize}

\section*{Acknowledgments}
AI assistants proposed cryptanalytic constructions and proofs during this research (including the Dual-$Q_0$ algebraic decomposition, $\mathrm{MAJ}$--$\mathrm{CH}$ cancellation, the Uniform-CV Transfer Theorem, bit-permuted multi-$E_{11}$ packing, and the $B{=}64$ singleton lower bound suggested during refereeing). The author also used AI assistance to formulate constraints for the CaDiCaL SAT solver, develop and test a custom algebraic solver in C, and revise the manuscript. The author takes responsibility for the mathematical claims, software, reported results, and final text.

\end{document}